\documentclass[
  reprint,
  aps,
  prd,
  nofootinbib,
  superscriptaddress
]{revtex4-1}

\usepackage{amssymb,amsmath,amstext,amsfonts}

\usepackage{bm}
\usepackage{graphicx}
\usepackage{xcolor}
\usepackage{lipsum}
\usepackage{braket}
\usepackage{comment}
\usepackage{hyperref}
\hypersetup{hidelinks,
  pdftitle={Probing full-shape cosmological collider signals with dark-ages 21\,cm fluctuations},
  pdfauthor={Shuntaro Aoki and Tomo Takahashi}}
\usepackage{mathrsfs}
\usepackage{physics}

\newcommand{\bsk}{\boldsymbol{k}}

\begin{document}

\title{Probing full-shape cosmological collider signals with dark-ages 21\,cm fluctuations}

\author{Shuntaro Aoki}
\email{shuntaro.aoki@riken.jp}
\affiliation{
  RIKEN Center for Interdisciplinary Theoretical and Mathematical Sciences
  (iTHEMS),\protect\\
  Wako, Saitama 351-0198, Japan
}

\author{Tomo Takahashi}
\email{tomot@cc.saga-u.ac.jp}
\affiliation{
Department of Physics, Saga University, Saga 840-8502, Japan
}

\begin{abstract}
We study cosmological-collider signals in Dark-Ages 21\,cm
observations using the full momentum dependence of scalar exchange
bispectra. We consider single-, double-, and triple-exchange
topologies and compare their full shapes with the conventional
squeezed-limit clock template. We find that the full exchange
bispectra can have only modest overlap with the clock template over
the complete triangle domain, despite their close resemblance in sufficiently squeezed configurations. 
Assuming a cosmic-variance-limited survey,
we perform a Fisher matrix analysis to forecast constraints on the exchange amplitude and mass parameter. 
As a result, the efficiency of particle-mass
spectroscopy varies strongly and nonmonotonically with both the exchanged mass and the exchange topology. We further examine the
impact of marginalizing over local, equilateral, and orthogonal
templates, and extend the analysis to nonperturbative quadratic
mixing, which can substantially alter the mass information
carried by the full bispectrum. We also examine the robustness of our forecasts against
uncertainties in the secondary bispectrum and changes
in the maximum interferometer baseline. These results demonstrate that signal detectability
and particle-mass spectroscopy are distinct aspects of
cosmological-collider searches and motivate to use the full bispectrum shapes in 21\,cm forecasts.

\end{abstract}

\maketitle

\tableofcontents

\section{Introduction}
\label{sec:introduction}
Inflation provides a framework for generating the primordial fluctuations that seeded the large-scale structure of the Universe. Beyond the nearly scale-invariant power spectrum, primordial non-Gaussianity offers a powerful probe of the dynamics and particle contents during the inflationary era. In particular, massive particles with masses comparable to the Hubble scale can leave characteristic non-analytic signatures in primordial correlation functions, providing the basis of the cosmological-collider program \cite{Chen:2009zp,Baumann:2011nk,Noumi:2012vr,Arkani-Hamed:2015bza}. The momentum dependence of these signals contains information not only about the presence of additional degrees of freedom, but also about their masses, spins, and interactions. These signatures have recently begun to be confronted directly with
cosmological observations, through dedicated searches in CMB data
\cite{Sohn:2024PlanckCC,Suman:2025PlanckCCII,
Kumar:2026BeyondHubble,Kumar:2026FullShapes,
Philcox:2026Limitations,Philcox:2026Dissecting,Liu:2026bpl}
and large-scale-structure data~\cite{Cabass:2025BOSSCC,Green:2026yev}.

The cosmic microwave background (CMB) currently provides the most mature observational constraints on primordial non-Gaussianity \cite{PlanckNG}. Its sensitivity is, however, ultimately degraded by the limited number of observable modes to probe the signal. The redshifted 21\,cm line of neutral hydrogen offers a qualitatively different opportunity. Tomographic observations can in principle reconstruct the three-dimensional distribution of neutral hydrogen over a wide range of redshifts and thereby access a vastly larger number of cosmological modes 
(see, e.g., 
\cite{FurlanettoOhBriggs2006,PritchardLoeb2012}
for a review of 21\,cm cosmology).

The cosmic Dark Ages 
($30 \lesssim z \lesssim 200$)
are particularly attractive for this purpose. Before first astrophysical objects are formed, the 21\,cm signal is purely determined by cosmology, during which 21\,cm fluctuations can probe underlying matter fluctuations without uncertainties from astrophysics, and a large 
number
of modes remains in the linear or weakly nonlinear regime. This makes the Dark Ages a comparatively clean window onto primordial physics. At the same time, observations at the corresponding low radio frequencies are extremely challenging because of the Earth's ionosphere, terrestrial radio-frequency interference, and bright astrophysical foregrounds. These considerations have motivated proposals for low-frequency observations from observatories on the moon or satellite orbiting around the moon (see, e.g., \cite{BullGuandalinAddis2024} for detailed studies of the modes that could be accessed by future lunar interferometers).

The potential of Dark-Ages 21\,cm observations for primordial non-Gaussianity has been studied in 
several previous works~\cite{MunozAliHaimoudKamionkowski2015,Meerburg:2016zdz,
Floss:2022grj,Floss:2022NGCov,Orlando:2023cross}. In particular, Ref.~\cite{MunozAliHaimoudKamionkowski2015} investigated the sensitivity of the Dark-Ages 21\,cm fluctuations over $30\lesssim z\lesssim100$ for primordial non-Gaussianities in cosmic-variance-limited experiments, and argued that the enormous number of available modes could lead to sensitivity far beyond that of the CMB. Ref.~\cite{Meerburg:2016zdz} subsequently studied the prospects for cosmological-collider searches using templates designed to capture the characteristic oscillatory behavior in the squeezed limit. These studies established the potential of 21\,cm fluctuations during the Dark Ages as a probe of heavy particles during inflation.

In the previous studies, however, only certain types of shapes have been considered. In particular, the squeezed limit does not in general capture all of the information encoded in the momentum dependence of massive exchange bispectra. Away from this limit, the correlator can exhibit additional structure that carries complementary information about the underlying masses and interactions, and may play an important role in distinguishing different primordial signals and constraining their parameters. Recent developments in analytic methods for cosmological correlators
have made the full momentum dependence of increasingly complicated
exchange processes accessible across the physical kinematic domain~\cite{ArkaniHamed:2018kmz,Baumann:2019oyu,Sleight:2019mgd,
Pimentel:2022, Jazayeri:2022,
Qin:2023ejc,Aoki:2023dynamical,Aoki:2024uyi,
Liu:2024generalTrees,Liu:2024dispersive,
Qin:2025boostbreaking,Werth:2024spectral,
Belrhali:2026KLFdouble}. This motivates going beyond squeezed-limit templates and asking how much information can be extracted from the full bispectrum shape in cosmological observations.

In this work, we investigate the prospects for 
probing
such full-shape particle spectroscopy with the Dark-Ages 21\,cm fluctuations. We consider scalar single-, double-, and triple-exchange bispectra and retain their complete momentum dependence. Related tree-level exchange structures have appeared in a variety of multifield and cosmological-collider settings
\cite{Pinol:2021flavor,Aoki:2024uyi,Aoki:2024jha,
Kumar:2026FullShapes}. If the corresponding tree-level couplings are present, these massive-exchange contributions can naturally dominate over loop-induced signals and therefore provide particularly promising targets for cosmological-collider searches. We first compare these signals with the conventional squeezed-limit clock template~\cite{Meerburg:2016zdz} and with the standard local, equilateral, and orthogonal shapes. We then perform a Fisher analysis to forecast constraints on the exchange amplitude and mass parameter, explicitly accounting for the amplitude--mass degeneracy and for marginalization over the standard comparison templates. We further study how the mass sensitivity varies across the exchanged-mass parameter space and extend the analysis to the regime in which the quadratic mixing is treated nonperturbatively.

Our main forecast is designed to isolate the information carried by the primordial full exchange shapes
from that of the standard commonly used templates.
We consider a cosmic-variance-limited
Dark-Ages survey over $30<z<100$.
This idealized setup provides a clean benchmark for comparing the detectability and mass-spectroscopy potential of different exchange topologies. We also examine the impact of uncertainties in the
secondary bispectrum and the dependence of our forecasts
on the maximum baseline.
A more experiment-specific forecast should additionally
incorporate instrumental noise, foreground effects,
and non-Gaussian contributions to the bispectrum covariance.
Recent studies have begun to quantify these effects for prospective lunar interferometers, particularly including the impact of foreground-wedge avoidance on the accessible mode volume \cite{BullGuandalinAddis2024,ZhangEtAl2026}. The present setup therefore serves as a baseline for assessing the intrinsic information content of the primordial signals.

The remainder of this paper is organized as follows. In Sec.~\ref{sec:model}, we introduce the scalar exchange bispectra and their full-shape representations. In Sec.~\ref{sec:methodology}, we describe the Fisher analysis methodology for 21\,cm survey during the Dark Ages to probe cosmological collider signals. Section~\ref{sec:results} presents the shape comparisons, amplitude and mass forecasts, template-marginalization results, and the extension to strong quadratic mixing,
followed by an examination of secondary non-Gaussianity
and the dependence on the maximum baseline. We summarize our conclusions in the final section.

\section{Model and primordial bispectra}
\label{sec:model}

\subsection{Interactions and conventions}
\label{sec:conventions}

We consider a canonically normalized inflaton fluctuation
$\phi$ coupled to a massive scalar $\sigma$ during inflation.
We evaluate their correlation functions in the de Sitter background approximation, treating the Hubble parameter $H$ and the
interaction coefficients as constant, and impose the
Bunch--Davies initial condition.
The massive field is characterized by
\begin{equation}
    \mu \equiv
    \sqrt{\frac{m^2}{H^2}-\frac94},
    \label{eq:mass_parameter}
\end{equation}
where, in the weak-mixing analysis, we restrict ourselves
to $m>3H/2$, for which $\mu$ is real.

\begin{figure*}[t]
    \centering
    \includegraphics[width=0.9\textwidth]
{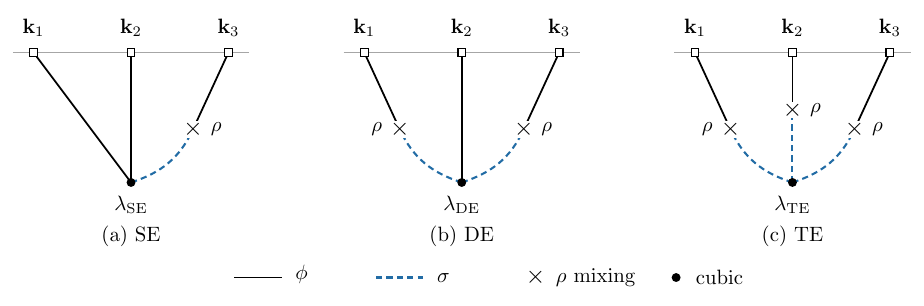}
    \caption{
    Tree-level diagrams for the single-exchange (SE),
    double-exchange (DE), and triple-exchange (TE)
    contributions to the inflaton bispectrum.
    Solid and dashed lines denote the inflaton fluctuation
    $\phi$ and the massive field $\sigma$, respectively.
    Crosses represent the mixing interaction
    $\rho\dot\phi\sigma$, and the central vertices
    carry the cubic couplings indicated in each panel.
    For SE and DE, cyclic permutations of the displayed
    external-momentum assignments are understood.
    }
    \label{fig:exchange_diagrams}
\end{figure*}

The interactions considered in this work are
\begin{equation}
\begin{aligned}
    S_{\mathrm{int}}
    = \int \mathrm{d}t\,\mathrm{d}^3x\,a^3
    \bigg[
        &\rho\,\dot\phi\,\sigma
        +\frac{\lambda_{\mathrm{SE}}}{2}
         \dot\phi^{\,2}\sigma
        \\
        &+\frac{\lambda_{\mathrm{DE}}}{2}
         \dot\phi\,\sigma^2
        +\frac{\lambda_{\mathrm{TE}}}{3!}\sigma^3
    \bigg].
    \label{eq:interactions}
\end{aligned}
\end{equation}
Here a dot denotes a derivative with respect to cosmic time,
and $\rho$ is the quadratic mixing coefficient.
In combination with the quadratic mixing, the three cubic interactions generate the single-exchange
(SE), double-exchange (DE), and triple-exchange (TE)
bispectra, respectively (see Fig.~\ref{fig:exchange_diagrams}).

We treat the quadratic mixing perturbatively and retain the leading tree-level contribution from each cubic interaction. We later extend the analysis to the strong-mixing regime, where the quadratic mixing is treated nonperturbatively, in Sec.~\ref{sec:strong_mixing}.
The corresponding coupling dependence is
\begin{equation}
\begin{aligned}
    B_{\mathrm{SE}}
    &\propto \lambda_{\mathrm{SE}}\rho,
    \\
    B_{\mathrm{DE}}
    &\propto \lambda_{\mathrm{DE}}\rho^2,
    \\
    B_{\mathrm{TE}}
    &\propto \lambda_{\mathrm{TE}}\rho^3.
\end{aligned}
    \label{eq:topology_coupling_dependence}
\end{equation}
In the DE and TE contributions, all internal massive lines
describe the same field $\sigma$ and therefore share the
mass parameter $\mu$.

At linear order, the inflaton fluctuation is related to the
curvature perturbation by
\begin{equation}
    \zeta
    = -\frac{H}{\dot{\bar\phi}}\,\phi,
    \label{eq:zeta_phi_relation}
\end{equation}
where $\bar\phi$ denotes the homogeneous inflaton background.
We define the primordial power spectrum and bispectrum through
\begin{align}
    \langle
        \zeta_{\mathbf{k}_1}\zeta_{\mathbf{k}_2}
    \rangle
    &=
    (2\pi)^3
    \delta^{(3)}(\mathbf{k}_1+\mathbf{k}_2)
    P_\zeta(k_1),
    \label{eq:power_spectrum_definition}
    \\
    \langle
        \zeta_{\mathbf{k}_1}
        \zeta_{\mathbf{k}_2}
        \zeta_{\mathbf{k}_3}
    \rangle
    &=
    (2\pi)^3
    \delta^{(3)}
    \left(\sum_{i=1}^3\mathbf{k}_i\right)
    B_\zeta(k_1,k_2,k_3).
    \label{eq:bispectrum_definition}
\end{align}
For the power spectrum, we use the scale-invariant,
leading-order expression
\begin{equation}
    P_\zeta(k)=\frac{A_\zeta}{k^3},
    \qquad
    A_\zeta=2\pi^2 A_s
    =\frac{H^4}{2\dot{\bar\phi}^{\,2}}.
    \label{eq:power_spectrum_convention}
\end{equation}
Corrections to the power spectrum from the quadratic
mixing are not included in the weak-mixing benchmark.\footnote{
The quadratic mixing generates corrections to the power spectrum starting at order $(\rho/H)^2$ in the weak-mixing regime; see, e.g., Refs.~\cite{Chen:2009zp,Baumann:2011nk,Chen:2012ge}. For constant parameters in the de Sitter approximation, this mainly modifies the overall normalization, which we neglect in the present benchmark analysis.
}

For each 
cubic interaction topology
$X\in\{\mathrm{SE},\mathrm{DE},\mathrm{TE}\}$,
we define a dimensionless raw shape by
\begin{equation}
    B_\zeta^X(k_1,k_2,k_3;\mu)
    =
    \frac{A_\zeta^2}{(k_1k_2k_3)^2}
    \mathcal A_X
    S_X^{\mathrm{raw}}(k_1,k_2,k_3;\mu).
    \label{eq:raw_shape_convention}
\end{equation}
The prefactor $\mathcal A_X$ contains the interaction
couplings and background quantities, while
$S_X^{\mathrm{raw}}$ contains the momentum and mass dependence.
With the interaction conventions of
Eq.~\eqref{eq:interactions}, the three amplitudes are
\begin{equation}
\begin{aligned}
    \mathcal A_{\mathrm{SE}}
    &=
    -(\lambda_{\mathrm{SE}}H)
    \left(\frac{\rho}{H}\right)
    \frac{\dot{\bar\phi}}{H^2},
    \\
    \mathcal A_{\mathrm{DE}}
    &=
    -\frac{\lambda_{\mathrm{DE}}}{2}
    \left(\frac{\rho}{H}\right)^2
    \frac{\dot{\bar\phi}}{H^2},
    \\
    \mathcal A_{\mathrm{TE}}
    &=
    -\left(\frac{\lambda_{\mathrm{TE}}}{H}\right)
    \left(\frac{\rho}{H}\right)^3
    \frac{\dot{\bar\phi}}{H^2}.
\end{aligned}
\label{eq:exchange_coupling_amplitudes}
\end{equation}
The explicit normalization of each raw shape is specified below.

Within the de Sitter 
background
approximation, the raw shapes are
scale invariant,
i.e., $S_X^{\mathrm{raw}}$ satisfies
\begin{equation}
\begin{aligned}
    &S_X^{\mathrm{raw}}
    (\lambda k_1,\lambda k_2,\lambda k_3;\mu)
    \\
    &\hspace{15mm}=
    S_X^{\mathrm{raw}}(k_1,k_2,k_3;\mu),
    \qquad \lambda>0,
\end{aligned}
    \label{eq:shape_scale_invariance}
\end{equation}
and are symmetric under permutations of the external momenta
after all exchange channels are included.
We retain the full dependence on physical triangle
configurations and on $\mu$, without 
using a squeezed-limit
approximation or a large-mass expansion.
Thus, ``full shape'' refers to retaining the full momentum dependence at a given perturbative order in the interactions.

For comparisons of momentum dependence at a fixed mass,
we also use the equilateral-normalized shapes
\begin{equation}
    S_X^{\mathrm{eq}}(k_1,k_2,k_3;\mu)
    \equiv
    \frac{
        S_X^{\mathrm{raw}}(k_1,k_2,k_3;\mu)
    }{
        S_X^{\mathrm{raw}}(1,1,1;\mu)
    },
    \label{eq:equilateral_normalized_shape}
\end{equation}
whenever the denominator is nonzero.
This normalization includes the sign of the equilateral value,
so that $S_X^{\mathrm{eq}}(1,1,1;\mu)=1$.
For the parameter forecasts, we instead use the raw shapes
and their mass derivatives, avoiding division by a
mass-dependent equilateral value that may cross zero.

\subsection{Single exchange}
\label{sec:single_exchange}
The single-exchange bispectrum is generated by one insertion
of the cubic interaction
$\lambda_{\mathrm{SE}}\dot\phi^{\,2}\sigma/2$
and one insertion of the quadratic mixing
$\rho\dot\phi\sigma$.
For the analytic representation of the SE shape, we use the closed-form three-point result of Ref.~\cite{Qin:2023ejc}, retaining its full momentum dependence.

Consider the channel $(12|3)$, in which the external legs
with momenta $k_1$ and $k_2$ attach to the cubic vertex,
while the massive internal line connects to the external
leg with momentum $k_3$ through the quadratic mixing.
Defining
\begin{equation}
    k_T \equiv k_1+k_2+k_3,
    \qquad
    u \equiv \frac{2k_3}{k_T},
    \label{eq:SE_channel_variable}
\end{equation}
we write the corresponding raw channel shape as
\begin{equation}
    S_{\mathrm{SE}}^{(12|3)}(k_i;\mu)
    =
    \frac{k_1k_2}{k_3^2}
    \mathcal K_\mu
\left(u\right).
    \label{eq:SE_channel_shape}
\end{equation}
The triangle inequalities imply $0<u\leq1$.
The dimensionless kernel $\mathcal K_\mu(u)$ is given
explicitly in Appendix~\ref{app:SE_kernel}.

The full single-exchange shape is obtained by adding
the three cyclic assignments of the external legs:
\begin{equation}
    S_{\mathrm{SE}}^{\mathrm{raw}}(k_i;\mu)
    =
    \sum_{\mathrm{cyc}}
    \frac{k_1k_2}{k_3^2}
    \mathcal K_\mu
\left( u \right).
    \label{eq:SE_full_shape}
\end{equation}
This expression is permutation symmetric and includes
both the oscillatory and non-oscillatory contributions
of the exchange diagram.

In this convention, the equilateral value is
\begin{equation}
    S_{\mathrm{SE}}^{\mathrm{raw}}(1,1,1;\mu)
    =
    3\mathcal K_\mu\left(\frac23\right).
    \label{eq:SE_equilateral_value}
\end{equation}
The analytic result is also cross-checked against
the mixed-propagator integral in
Eq.~\eqref{eq:SE_mixed_crosscheck}.
Details of the numerical validation are presented
in Appendix~\ref{app:validation}.

\subsection{Double exchange}
\label{sec:double_exchange}

The double-exchange bispectrum is generated by one insertion
of the cubic interaction
$\lambda_{\mathrm{DE}}\dot\phi\sigma^2/2$
and two insertions of the quadratic mixing
$\rho\dot\phi\sigma$.
For the analytic representation of the DE shape, we use the equal-mass specialization of the exact double-exchange solution of Ref.~\cite{Aoki:2024uyi}.

We introduce the momentum ratios
\begin{equation}
    r_i \equiv \frac{2k_i}{k_T},
    \qquad
    r_1+r_2+r_3=2,
    \label{eq:DE_momentum_ratios}
\end{equation}
with $0<r_i<1$ in the interior of the physical triangle domain.

Consider the channel $(1|2|3)$, in which the external
leg with momentum $k_2$ attaches to the central cubic vertex.
The two massive internal lines connect this vertex
to the external legs with momenta $k_1$ and $k_3$
through the quadratic mixings.
The raw channel shape is
\begin{equation}
    S_{\mathrm{DE}}^{(1|2|3)}(k_i;\mu)
    =
    \frac{2\pi^2}{\cosh^2(\pi\mu)}
    \frac{k_1k_2k_3}{k_T^3}
    \mathcal R_\mu(r_1,r_3).
    \label{eq:DE_channel_shape}
\end{equation}
The equal-mass kernel obeys
\begin{equation}
    \mathcal R_\mu(r,s)
    =
    \mathcal R_\mu(s,r),
    \label{eq:DE_kernel_symmetry}
\end{equation}
and its explicit representation is given
in Appendix~\ref{app:DE_kernel}.

Adding the three choices of the external leg
attached to the central vertex gives
\begin{equation}
    S_{\mathrm{DE}}^{\mathrm{raw}}(k_i;\mu)
    =
    \frac{2\pi^2}{\cosh^2(\pi\mu)}
    \frac{k_1k_2k_3}{k_T^3}
    \sum_{\mathrm{cyc}}
    \mathcal R_\mu(r_1,r_2).
    \label{eq:DE_full_shape}
\end{equation}
The symmetry of the kernel makes the full shape
invariant under all permutations of the external momenta.
The equilateral value is
\begin{equation}
    S_{\mathrm{DE}}^{\mathrm{raw}}(1,1,1;\mu)
    =
    \frac{2\pi^2}{9\cosh^2(\pi\mu)}
    \mathcal R_\mu\left(\frac23,\frac23\right).
    \label{eq:DE_equilateral_value}
\end{equation}
As 
in
SE, the full DE shape retains both oscillatory
and non-oscillatory contributions over the complete
physical triangle domain.
The analytic expression is cross-checked against
the mixed-propagator integral in
Eq.~\eqref{eq:DE_mixed_crosscheck}.
In the mass derivatives used below, the common mass
parameter of the two internal lines is varied simultaneously.

\subsection{Triple exchange}
\label{sec:triple_exchange}

The triple-exchange bispectrum is generated by one insertion
of the cubic self-interaction
$\lambda_{\mathrm{TE}}\sigma^3/3!$
and three insertions of the quadratic mixing
$\rho\dot\phi\sigma$.
To evaluate this contribution, we use a mixed propagator
$\mathcal M_a(k;\eta)$~\cite{Chen:2017ryl}, which connects a late-time external
inflaton fluctuation to a massive field at conformal
time $\eta$ on the Schwinger--Keldysh branch $a$.
Each mixed propagator includes one quadratic mixing insertion.
Its definition and explicit representation are given
in Appendix~\ref{app:mixed_propagator}.

In terms of the mixed propagator, the bispectrum reduces to a single time integral,
\begin{equation}
\begin{aligned}
    B_\phi^{\mathrm{TE}}(k_i;\mu)
    ={}&
    -2\lambda_{\mathrm{TE}}
    \operatorname{Im}
    \int_{-\infty}^{0}
    \mathrm{d}\eta\,a^4(\eta)
    \prod_{i=1}^{3}
    \mathcal M_+(k_i;\eta).
\end{aligned}
    \label{eq:TE_mixed_integral}
\end{equation}
The factor $3!$ from contracting the three massive fields
cancels the $1/3!$ in the cubic interaction.
This expression is already symmetric under permutations
of the external momenta, so no additional cyclic
assignments are required.

For numerical evaluation, we rotate the integration
contour to $\eta=\mathrm{i}y$ with $y>0$ and write
\begin{equation}
    \mathcal M_+(k;\mathrm{i}y)
    =
    \frac{\rho H}{2k^3}
    (ky)^2e^{-ky}E_\mu(ky)\,.
    \label{eq:TE_E_definition}
\end{equation}
The explicit function $E_\mu$ is given
in Appendix~\ref{app:mixed_propagator}.
Introducing
\begin{equation}
    q_i\equiv\frac{k_i}{k_T},
    \qquad
    \sum_{i=1}^{3}q_i=1,
    \qquad
    T\equiv k_Ty,
    \label{eq:TE_dimensionless_variables}
\end{equation}
the raw TE shape is
\begin{equation}
\begin{aligned}
    S_{\mathrm{TE}}^{\mathrm{raw}}(k_i;\mu)
    ={}&
    q_1q_2q_3\,
    \operatorname{Re}
    \int_0^\infty
    \mathrm{d}T\,T^2e^{-T}
    \prod_{i=1}^{3}E_\mu(q_iT).
\end{aligned}
    \label{eq:TE_full_shape}
\end{equation}
Equation~\eqref{eq:TE_full_shape} retains the full
momentum dependence at leading order in the mixing
and is manifestly scale invariant and permutation symmetric.

The equilateral value follows by setting $q_i=1/3$:
\begin{equation}
\begin{aligned}
    &S_{\mathrm{TE}}^{\mathrm{raw}}(1,1,1;\mu)
    \\
    &\quad=
    \frac{1}{27}
    \operatorname{Re}
    \int_0^\infty
    \mathrm{d}T\,T^2e^{-T}
    \left[E_\mu\left(\frac{T}{3}\right)\right]^3.
\end{aligned}
    \label{eq:TE_equilateral_value}
\end{equation}
For the TE representation above, we evaluate the remaining
one-dimensional integral numerically.\footnote{An analytic representation of the
triple-exchange bispectrum has recently been derived in
Refs.~\cite{Chen:2026khu,Ahmed:2026qtc,Aoki:2026nqr,McCune:2026vqb}.}

\subsection{Comparison templates}
\label{sec:shape_comparison}

To compare the full exchange bispectra with
a squeezed-limit description, we use the
clock template of Ref.~\cite{Meerburg:2016zdz}.
We also introduce the standard local, equilateral,
and orthogonal primordial templates.
Their amplitudes are treated as nuisance parameters
in the robustness tests below.

The clock template in Ref.~\cite{Meerburg:2016zdz} is
\begin{equation}
\begin{aligned}
    S_{\mathrm{clock}}(k_i;\mu)
    ={}&
    \frac{3^{7/2}}{2}
    \sum_{\mathrm{cyc}}
    A_G(\alpha_{ijk})\,
    \alpha_{ijk}^{-1/2}
    \\
    &\quad\times
    \sin\left[
        \mu\ln\left(\frac{\alpha_{ijk}}{2}\right)
    \right],
\end{aligned}
    \label{eq:clock_template}
\end{equation}
where
\begin{equation}
    \alpha_{ijk}\equiv\frac{k_j+k_k}{k_i} \,.
    \label{eq:clock_momentum_ratio}
\end{equation}
Following Ref.~\cite{Meerburg:2016zdz},
we use a generalized Gaussian window function
\begin{equation}
    A_G(\alpha)
    \equiv
   1-\exp\left[
        -\left(\frac{\alpha-1}{\gamma_1}\right)^{\gamma_2}
    \right] 
    \label{eq:clock_envelope}
\end{equation}
where $\gamma_1$ and $\gamma_2$ control the cutoff scale
and the sharpness of the transition, respectively.
This window function suppresses configurations that
are not strongly squeezed.
For this purpose, we set the parameters to $\gamma_1 = \gamma_2 = 10$ so as to retain most of the information contained in the first oscillatory features \cite{Meerburg:2016zdz}.
We retain the original template normalization
and fix the oscillation phase to zero.

The physical squeezed-limit phase generally depends
on both the topology and the mass~\cite{Qin:2022lva}.
The fixed-phase clock template is therefore used
as a specified comparison benchmark, rather than
as an exact representation of all three exchange shapes.

We also compare the exchange bispectra with the standard local,
equilateral, and orthogonal templates.  For compactness, define
\begin{equation}
    U(k_i)\equiv
    \sum_{\mathrm{cyc}}
    \frac{k_1^2}{k_2k_3},
    \qquad
    V(k_i)\equiv
    \sum_{i\ne j}\frac{k_i}{k_j},
    \label{eq:standard_template_auxiliaries}
\end{equation}
where the second sum contains six ordered terms.
The standard local, equilateral, and orthogonal templates~\cite{Komatsu:2001rj,Creminelli:2005hu,Senatore:2009gt},
written in our shape convention, are
\begin{align}
    S_{\mathrm{local}}(k_i)
    &=\frac13 U(k_i),
    \label{eq:local_template}
    \\
    S_{\mathrm{equil}}(k_i)
    &=-U(k_i)-2+V(k_i),
    \label{eq:equilateral_template}
    \\
    S_{\mathrm{orth}}(k_i)
    &=-3U(k_i)-8+3V(k_i).
    \label{eq:orthogonal_template}
\end{align}
All three standard templates are normalized to unity at the equilateral point. 
Since their amplitudes are marginalized in our Fisher analysis, this normalization does not affect expected constraints presented later.

\section{Survey benchmark and Fisher methodology}
\label{sec:methodology}
\subsection{Dark-ages 21\,cm survey}
\label{sec:survey}

We consider a full-sky survey of Dark-Ages 21\,cm
fluctuations over the redshift range and with the
minimum comoving wavenumber given by
\begin{equation}
    30<z<100,
    \qquad
    k_{\min}=0.005\,\mathrm{Mpc}^{-1}.
    \label{eq:survey_range}
\end{equation}
The purpose of this paper is to discuss the importance
of the full-shape information of cosmological-collider
signals, and hence we take a simplified approach in which
we assume Gaussian, cosmic-variance-limited covariance
with no instrumental noise or foreground effects.
In our main forecasts, we focus on the primordial
bispectra, and separately examine the impact of
the secondary bispectrum induced by non-linear gravitational collapse on the expected constraints on the cosmological-collider signals in Sec.~\ref{sec:secondary_ng}.
Although non-Gaussian contributions to the bispectrum
covariance~\cite{Floss:2022NGCov} are not included in
our Fisher analysis, their possible impact on our
forecasts is discussed in Sec.~\ref{sec:baseline_dependence}.

The background Hubble expansion is given by
\begin{equation}
\begin{aligned}
    H_{\mathrm{bg}}^2(z)
    =(H_0/h)^2\big[
        &\Omega_r h^2(1+z)^4
        \\
        &+\Omega_m h^2(1+z)^3
        +\Omega_\Lambda h^2
    \big]\,,
\end{aligned}
\label{eq:survey_expansion_rate}
\end{equation}
with which we can evaluate the comoving distance to some redshift $z$ and the sky volume as
\begin{equation}
    \chi(z)
    =
    c\int_0^z
    \frac{\mathrm{d}z'}{H_{\mathrm{bg}}(z')},
    \qquad
    \frac{\mathrm{d}V}{\mathrm{d}z}
    =
    \frac{4\pi c\,\chi^2(z)}{H_{\mathrm{bg}}(z)}.
    \label{eq:survey_geometry}
\end{equation}
We adopt a spatially flat $\Lambda$CDM cosmology with
$\Omega_m h^2 =0.143$ and $H_0=67.3\,\mathrm{km\,s^{-1}\,Mpc^{-1}}$, consistent with Ref.~\cite{Planck:2018vyg}.
The total shell volume is approximately
\begin{equation}
    V_{30<z<100}
    =
    2.4\times10^{12}\,\mathrm{Mpc}^3.
    \label{eq:survey_volume}
\end{equation}

Our main benchmark adopts 
an interferometer
baseline $b_{\max}=100\,\mathrm{km}$.
In Sec.~\ref{sec:baseline_dependence}, we also consider cases with a shorter baseline when we discuss the impact of non-Gaussian covariance.
Following the angular-resolution prescription of
Ref.~\cite{Meerburg:2016zdz}, we define
\begin{equation}
    K_b(z)
    =
    \frac{2\pi\nu_{21}b_{\max}}
         {c(1+z)\chi(z)},
    \label{eq:baseline_cutoff}
\end{equation}
where $\nu_{21}=1.4\times10^9\,\mathrm{Hz} $.
We implement this resolution scale as an isotropic
upper cutoff on the momentum magnitudes.
This is an idealized prescription rather than
a detailed model of the array response.
For the above set of cosmological parameters, we numerically find
\begin{equation}
\begin{aligned}
    K_b(z=30)&\simeq8.2\,\mathrm{Mpc}^{-1},
    \\
    K_b(z=65)&\simeq3.6\,\mathrm{Mpc}^{-1},
    \\
    K_b(z=100)&\simeq2.3\,\mathrm{Mpc}^{-1}.
\end{aligned}
    \label{eq:baseline_cutoff_values}
\end{equation}
We examine the dependence of our forecasts on
the maximum baseline in Sec.~\ref{sec:baseline_dependence}.

For auxiliary shape comparisons and normalization
checks, we also consider a constant upper cutoff
$k_{\max}=10\,\mathrm{Mpc}^{-1}$ over the same
redshift interval.
We distinguish this constant-cutoff benchmark
from the redshift-dependent baseline benchmark~\eqref{eq:baseline_cutoff}
(see also Sec.~\ref{sec:baseline_dependence}).

\subsection{Fisher matrix and marginalized errors}
\label{sec:fisher_matrix}

We forecast the amplitude and mass uncertainties for
each exchange topology separately using a Fisher matrix
analysis.

The Fisher matrix is given by
\begin{align}
\label{eq:fisher}
F_{ij}^A(z)
&=
\sum_{I,J}
\frac{\partial B_{\delta T_b,I}^A(z)}{\partial\theta_i}
(C^{-1})_{IJ}
\frac{\partial B_{\delta T_b,J}^A(z)}{\partial\theta_j}\,,
\end{align}
where $\theta_i$ is a parameter characterizing the
primordial bispectrum, and $B_{\delta T_b}^A$ is the
bispectrum of the brightness temperature, which can
be written as
\begin{align}
B_{\delta T_b}^A(\bsk_1,\bsk_2,\bsk_3;z)
&=
B_A(k_1,k_2,k_3)
\nonumber\\
&\quad\times
\prod_{i=1}^3
\left[
(\alpha+\overline{T}_{21}\mu_i^2)
\mathcal T(k_i,z)
\right]\,,
\end{align}
where $\alpha=\mathrm{d}T_{21}/\mathrm{d}\delta_b$
with $\delta_b$ being the baryon density fluctuation,
$\overline{T}_{21}$ is the background brightness
temperature, and $\mu_i$ is the cosine of the angle
between the wavevector $\bsk_i$ and the line of sight.
$\mathcal T$ is the transfer function.
Here $B_A(k_1,k_2,k_3)$ is the primordial bispectrum
defined in Eq.~\eqref{eq:bispectrum_definition},
where $A\in\{\mathrm{L,E,O,SE,DE,TE,clock}\}$,
with L, E, and O denoting the local, equilateral,
and orthogonal templates, respectively. 
The indices $I,J$ label triangle configurations.
We denote the upper wavenumber cutoff by
\begin{equation}
    K(z)=
    \begin{cases}
        K_b(z), & \text{baseline benchmark},\\
        k_{\max}, & \text{constant-cutoff benchmark}.
    \end{cases}
    \label{eq:upper_wavenumber_cutoff}
\end{equation}
The sum over triangle configurations is given by
\begin{equation}
\sum_I
\equiv
\sum_{k_1=k_{\min}}^{K(z)}
\sum_{k_2=k_1}^{K(z)}
\sum_{k_3=\max(k_1,k_2-k_1)}^{k_2}\,.
\end{equation}
$C_{IJ}$ is the Gaussian covariance matrix given by
\begin{align}
\label{eq:cov}
C_{IJ}
={}&
\frac{(2\pi)^3}{V_i}
\frac{\pi s_{123}}{d k_1d k_2d k_3}
\nonumber\\
&\times
\frac{
P_{\delta T_b}(\bsk_1,z)
P_{\delta T_b}(\bsk_2,z)
P_{\delta T_b}(\bsk_3,z)
}{k_1k_2k_3}
\delta_{IJ}\,,
\end{align}
where $V_i$ is the comoving volume of the redshift bin,
$d k_j$ denotes the wavenumber bin width,
and $s_{123}$ is the symmetry factor, taking the
values $6$, $2$, and $1$ for equilateral, isosceles,
and scalene triangles, respectively.
The power spectrum of the brightness temperature is
given by
\begin{align}
\label{eq:power}
P_{\delta T_b}(\bsk_i,z)
&=
(\alpha+\overline{T}_{21}\mu_i^2)^2
\mathcal T^2(k_i,z)P_\zeta(k_i)\, ,
\end{align}
where $P_\zeta(k)$ is the primordial curvature power
spectrum. 
In the following analysis, we adopt the scale-invariant primordial power spectrum with the amplitude at the reference scale $k_{\rm ref}=0.05\,{\rm Mpc}^{-1}$, $A_s=2.2\times10^{-9}$.
Although the value of $A_s$ adopted here was obtained by varying the spectral index $n_s$ in~\cite{Planck:2018vyg}, we use it as a reference value.

Since the parameters $\theta_i$ enter only through
the primordial bispectrum $B_A(k_1,k_2,k_3)$, we have
\begin{align}
\label{eq:derB}
\frac{\partial B_{\delta T_b,I}^A(z)}{\partial\theta_i}
&=
\frac{\partial B_A(k_1,k_2,k_3)}{\partial\theta_i}
\nonumber\\
&\quad\times
\prod_{j=1}^3
\left[\alpha+\overline{T}_{21}\mu_j^2\right]
\mathcal T(k_j,z)\,.
\end{align}

For the primordial bispectrum, the transfer functions and 
the angular dependence
cancel in the Fisher matrix under 
the assumption of the cosmic-variance-limited setup.
Using the diagonal covariance matrix $C_{IJ}$,
taking the continuum limit, and summing over
redshift bins, we can express the Fisher matrix
\eqref{eq:fisher} as
\begin{equation}
\begin{aligned}
   F_{ij}^A =&
    \frac{1}{8\pi^4}
    \int_{30}^{100}
    \mathrm{d}z\,
    \frac{\mathrm{d}V}{\mathrm{d}z}  \,\int_{\mathcal V_K(z)}
    \mathrm{d}k_1\,\mathrm{d}k_2\,\mathrm{d}k_3
    \\
    &\times
   \,
    \frac{
        k_1k_2k_3\,
        B_{A,i} B_{A, j}
    }{
        P_{\zeta}(k_1)
        P_{\zeta}(k_2)
        P_{\zeta}(k_3)
    }
    \,.
\end{aligned}
\label{eq:21cm_bispectrum_inner_product}
\end{equation}
Here $B_{A,i}\equiv\partial B_A/\partial\theta_i$. In the continuum limit, $s_{123}=1$ almost everywhere.
The integration domain $\mathcal V_K(z)$ contains
triangles satisfying
$k_{\min}\leq k_i\leq K(z)$, ordered as
$k_1\leq k_3\leq k_2$, so that each physical triangle
configuration is counted once.\footnote{Ref.~\cite{Meerburg:2016zdz} fixes the largest side but leaves
the remaining two sides unordered, which gives a Fisher
normalization larger by a factor of two for the same prefactor.
We instead use a unique ordered triangle domain, consistent
with the convention of Ref.~\cite{Floss:2022grj}.}

For later convenience, we define the bispectrum inner product as follows:
\begin{equation}
\begin{aligned}
    \langle B_A,B_B\rangle_B
    \equiv{}&
    \frac{1}{8\pi^4}
    \int_{30}^{100}
    \mathrm{d}z\,
    \frac{\mathrm{d}V}{\mathrm{d}z}
    \\
    &\times
    \int_{\mathcal V_K(z)}
    \mathrm{d}k_1\,\mathrm{d}k_2\,\mathrm{d}k_3\,
    \frac{
        k_1k_2k_3\,B_A B_B
    }{
        P_\zeta(k_1)P_\zeta(k_2)P_\zeta(k_3)
    } \,.
\end{aligned}
\label{eq:bispectrum_inner_product}
\end{equation}
Here the subscript $B$ on the bracket distinguishes the bispectrum
inner product from the shape inner product defined
later. By using the inner product defined above, the Fisher matrix~\eqref{eq:21cm_bispectrum_inner_product} can be written as 
\begin{equation}
    F_{ij}^A
    =
    \left\langle
        \frac{\partial B_A}{\partial \theta_i},
        \frac{\partial B_A}{\partial \theta_j}
    \right\rangle_B,
    \label{eq:exchange_fisher_matrix}
\end{equation}
where the derivatives are evaluated at the fiducial
parameter values.
We use the Gaussian covariance specified by the survey benchmark and hold it fixed when taking parameter derivatives.

For scale-invariant bispectra, we separate the overall amplitude 
from the shape by writing
\begin{equation}
    B_A=\mathcal A_A B_A^{(0)},
    \label{eq:generic_amplitude_decomposition}
\end{equation}
where
\begin{equation}
    B_A^{(0)}(k_i)
    =
    \frac{A_\zeta^2}{(k_1k_2k_3)^2}
    S_A(k_i).
    \label{eq:generic_shape_bispectrum}
\end{equation}
Here $\mathcal A_A$ denotes the overall amplitude and
$B_A^{(0)}$ the corresponding unit-amplitude bispectrum.
For the exchange signals,
$B_A=B_\zeta^X$ and $S_A=S_X^{\mathrm{raw}}$ as defined in
Eq.~\eqref{eq:raw_shape_convention}, while
$\mathcal A_A=\mathcal A_X$, where $\mathcal A_X$ is the
coupling-dependent prefactor defined in
Eq.~\eqref{eq:exchange_coupling_amplitudes}.
For the local, equilateral, and orthogonal comparison templates,
$\mathcal A_A$ denotes a freely varying nuisance amplitude
multiplying each template.

Note that in the integrand in
Eq.~\eqref{eq:bispectrum_inner_product},
the momentum-dependent prefactors cancel, yielding
\begin{equation}
    \frac{
        k_1k_2k_3\,B_A^{(0)}B_B^{(0)}
    }{
        P_\zeta(k_1)P_\zeta(k_2)P_\zeta(k_3)
    }
    =
    A_\zeta S_A S_B.
    \label{eq:shape_weight_cancellation}
\end{equation}

To perform the wavenumber integral, we set
\begin{equation}
    K\equiv k_2,
    \qquad
    x\equiv\frac{k_1}{K},
    \qquad
    y\equiv\frac{k_3}{K},
    \label{eq:triangle_coordinates}
\end{equation}
and restrict 
the integral 
to $k_1\leq k_3$.
The ordered shape domain is
\begin{equation}
    0<x\leq1,
    \qquad
    \max(x,1-x)\leq y\leq1 \,,
    \label{eq:ordered_triangle_domain}
\end{equation}
and then
the Jacobian is
$\mathrm{d}k_1\,\mathrm{d}k_2\,\mathrm{d}k_3
=K^2\,\mathrm{d}K\,\mathrm{d}x\,\mathrm{d}y$.
For fixed $x$ and $z$, the allowed scale interval is
\begin{equation}
    \frac{k_{\min}}{x}\leq K\leq K(z).
    \label{eq:allowed_scale_interval}
\end{equation}

After integrating over $K$, the bispectrum inner product~\eqref{eq:bispectrum_inner_product}
can be written as
\begin{equation}
\begin{aligned}
    \langle B_A^{(0)},B_B^{(0)}\rangle_B
    ={}&
\int_0^1\mathrm{d}x\,W_K(x)
    \\
    &\times
    \int_{\max(x,1-x)}^1
    \mathrm{d}y\,
    S_A(x,1,y)S_B(x,1,y),
\end{aligned}
\label{eq:absolute_shape_inner_product}
\end{equation}
where
\begin{equation}
\begin{aligned}
    W_K(x)
    ={}&
    \frac{A_\zeta}{24\pi^4}
    \int_{30}^{100}
    \mathrm{d}z\,
    \frac{\mathrm{d}V}{\mathrm{d}z}
    \left[
        K^3(z)-\left(\frac{k_{\min}}{x}\right)^3
    \right]_+,
\end{aligned}
    \label{eq:absolute_shape_weight}
\end{equation}
and $[q]_+\equiv\max(q,0)$.
The positive-part prescription sets the weight
to zero whenever the scale interval is empty.

For the constant-cutoff benchmark $K(z)=k_{\max}$,
let $\epsilon=k_{\min}/k_{\max}$.
The absolute inner product factorizes as
\begin{equation}
\langle B_A^{(0)},B_B^{(0)}\rangle_B
    =
    \mathcal N_{\mathrm{ideal}}
    \langle S_A,S_B\rangle_S,
    \label{eq:constant_cutoff_factorization}
\end{equation}
where
\begin{equation}
    \mathcal N_{\mathrm{ideal}}
    =
    \frac{V A_\zeta k_{\max}^3}{24\pi^4},
    \label{eq:ideal_fisher_normalization}
\end{equation}
with $V$ being the total survey volume, and
\begin{equation}
\begin{aligned}
    \langle S_A,S_B\rangle_S
    \equiv{}&
\int_\epsilon^1\mathrm{d}x\,
    \left[1-\left(\frac{\epsilon}{x}\right)^3\right]
    \\
    &\times
    \int_{\max(x,1-x)}^1
    \mathrm{d}y\,
    S_A(x,1,y)S_B(x,1,y).
\end{aligned}
    \label{eq:dimensionless_shape_inner_product}
\end{equation}
For $k_{\max}=10\,\mathrm{Mpc}^{-1}$,
we have $\epsilon=5\times10^{-4}$ and
$\mathcal N_{\mathrm{ideal}}\simeq4.4\times10^4$.

For either benchmark, we define the cosine between two shapes
$S_A$ and $S_B$ through their corresponding unit-amplitude
bispectra:
\begin{equation}
    \mathcal C(S_A,S_B)
    \equiv
    \frac{
        \langle B_A^{(0)},B_B^{(0)}\rangle_B
    }{
        \sqrt{
            \langle B_A^{(0)},B_A^{(0)}\rangle_B
            \langle B_B^{(0)},B_B^{(0)}\rangle_B
        }
    }.
    \label{eq:shape_cosine}
\end{equation}
For the constant-cutoff benchmark,
Eq.~\eqref{eq:constant_cutoff_factorization} equivalently gives 
\begin{equation}
    \mathcal C(S_A,S_B)
    =
    \frac{
        \langle S_A,S_B\rangle_S
    }{
        \sqrt{
            \langle S_A,S_A\rangle_S
            \langle S_B,S_B\rangle_S
        }
    }.
    \label{eq:shape_cosine_dimensionless}
\end{equation}
The overall normalization
$\mathcal N_{\mathrm{ideal}}$ therefore cancels from the cosine.

\subsection{Amplitude and mass parameters}
\label{sec:amplitude_mass_parameters}

For each exchange topology, we treat the overall amplitude
and the mass parameter $\mu$ as independent parameters.
The physical bispectrum is written as Eq.~\eqref{eq:raw_shape_convention}:
\begin{equation}
    B_\zeta^X(k_i;\mu)
    =
    \frac{A_\zeta^2}{(k_1k_2k_3)^2}
    \mathcal A_X S_X^{\mathrm{raw}}(k_i;\mu),
    \label{eq:physical_exchange_amplitude}
\end{equation}
where $\mathcal A_X$ contains the coupling-dependent
prefactor~\eqref{eq:exchange_coupling_amplitudes}.
The raw shape retains both the momentum dependence
and the mass dependence of the exchange contribution.

To specify the amplitude convention used in the forecasts,
we choose a reference 
value for the mass and its corresponding $S_X^{\rm raw}$ as
\begin{equation}
    \mu_{\mathrm{ref}}=1,
    \qquad
    s_X^{\mathrm{ref}}
    \equiv
    S_X^{\mathrm{raw}}(1,1,1;\mu_{\mathrm{ref}}).
    \label{eq:reference_mass_and_shape}
\end{equation}
We then define the reference amplitude 
value
by
\begin{equation}
\mathcal A_X
    =   \frac{6f_{\mathrm{NL}}^{X,\mathrm{ref}}}
         {s_X^{\mathrm{ref}}}.
    \label{eq:reference_amplitude_definition}
\end{equation}
Thus, at the reference mass 
value,
\begin{equation}
    B_\zeta^X(k,k,k;\mu_{\mathrm{ref}})
    =
    \frac{6f_{\mathrm{NL}}^{X,\mathrm{ref}}A_\zeta^2}
         {k^6}.
    \label{eq:reference_equilateral_amplitude}
\end{equation}
Here $f_{\mathrm{NL}}^{X,\mathrm{ref}}$ is simply a convenient normalization of the exchange amplitude, defined through its equilateral value at $\mu_{\mathrm{ref}}$. 

At arbitrary $\mu$, the bispectrum~\eqref{eq:physical_exchange_amplitude} therefore takes the form
\begin{equation}
\begin{aligned}
    B_\zeta^X(k_i;\mu)
    ={}&
    \frac{A_\zeta^2}{(k_1k_2k_3)^2}
    \frac{6f_{\mathrm{NL}}^{X,\mathrm{ref}}}
         {s_X^{\mathrm{ref}}}
     S_X^{\mathrm{raw}}(k_i;\mu).
\end{aligned}
    \label{eq:reference_amplitude_bispectrum}
\end{equation}
The reference normalization $s_X^{\mathrm{ref}}$
is held fixed as $\mu$ varies.
In particular, we do not renormalize the shape
to unity at the equilateral configuration at each mass.
Consequently, the mass dependence of the raw shape,
including its overall magnitude, is retained.

The parameters used for each topology are
\begin{equation}
    \boldsymbol{\theta}
    =
    \bigl(f_{\mathrm{NL}}^{X,\mathrm{ref}},\mu\bigr).
    \label{eq:exchange_parameter_vector}
\end{equation}
Their bispectrum derivatives are 
given by
\begin{equation}
\begin{aligned}
    \frac{\partial B_\zeta^X}
         {\partial f_{\mathrm{NL}}^{X,\mathrm{ref}}}
    &=
    \frac{A_\zeta^2}{(k_1k_2k_3)^2}
    \frac{6}{s_X^{\mathrm{ref}}}
    S_X^{\mathrm{raw}},
    \\
    \left.
    \frac{\partial B_\zeta^X}{\partial\mu}
    \right|_{f_{\mathrm{NL}}^{X,\mathrm{ref}}}
    &=
    \frac{A_\zeta^2}{(k_1k_2k_3)^2}
    \frac{6f_{\mathrm{NL}}^{X,\mathrm{ref}}}
         {s_X^{\mathrm{ref}}}
    \partial_\mu S_X^{\mathrm{raw}}.
\end{aligned}
    \label{eq:exchange_parameter_derivatives}
\end{equation}
The mass derivative is evaluated at fixed momentum
configuration and fixed overall amplitude.

For brevity, we write
$f\equiv f_{\mathrm{NL}}^{X,\mathrm{ref}}$ for the analysis of a given topology.
In the parameter order $(f,\mu)$, 
we denote the Fisher matrix as
\begin{equation}
    F^X
    =
    \begin{pmatrix}
        F_{ff}^X & F_{f\mu}^X \\
        F_{f\mu}^X & F_{\mu\mu}^X
    \end{pmatrix}.
    \label{eq:two_parameter_fisher_matrix}
\end{equation}
The off-diagonal entry measures the overlap
between the amplitude and mass derivatives
of the bispectrum.

By inverting the Fisher matrix, we can obtain the covariance matrix as
\begin{equation}
    \Sigma^X=(F^X)^{-1},
    \label{eq:fisher_parameter_covariance}
\end{equation}
and the marginalized uncertainties are evaluated as 
\begin{equation}
    \sigma_f^X=\sqrt{\Sigma_{ff}^X},
    \qquad
    \sigma_\mu^X=\sqrt{\Sigma_{\mu\mu}^X}.
    \label{eq:marginalized_parameter_errors}
\end{equation}
In particular, the mass information after
marginalizing over the amplitude is
\begin{equation}
    F_{\mu\mu}^{X,\mathrm{marg}}
    =
    F_{\mu\mu}^X
    -
    \frac{(F_{f\mu}^X)^2}{F_{ff}^X},
    \label{eq:amplitude_marginalized_mass_information}
\end{equation}
so that
\begin{equation}
    \sigma_\mu^X
    =
    \left(
        F_{\mu\mu}^{X,\mathrm{marg}}
    \right)^{-1/2}.
    \label{eq:amplitude_marginalized_mass_error}
\end{equation}
The subtraction removes the component of
the mass derivative that is parallel
to the amplitude derivative.
Thus, the marginalized mass constraint measures
the change in the bispectrum that cannot be
absorbed into an overall amplitude rescaling.
If the amplitude is held fixed instead,
the conditional mass uncertainty is
$(F_{\mu\mu}^X)^{-1/2}$.

For a given fiducial mass, we define the signal-to-noise ratio
of the full exchange bispectrum as
\begin{equation}
\begin{aligned}
    \left(\frac{S}{N}\right)_{\mathrm{full}}^2
    &=
     \langle B_\zeta^X,B_\zeta^X\rangle_B
    =f^2 F_{ff}^X.
\end{aligned}
    \label{eq:full_bispectrum_signal_to_noise}
\end{equation}
The last equality follows from the linear dependence
$B_\zeta^X\propto f$ at fixed $\mu$.
This quantity characterizes the detectability of the
bispectrum at the specified fiducial mass, before
marginalizing over the comparison templates.

\subsection{Marginalization over comparison templates}
\label{sec:template_marginalization}

Since the standard local, equilateral, and orthogonal
templates may partially mimic the exchange signals,
we aim to isolate the components of the exchange
bispectra that cannot be represented by these templates.
To this end, we perform forecasts in which their
amplitudes are varied simultaneously with the exchange
parameters.
The total primordial bispectrum is written as
\begin{equation}
\begin{aligned}
    B_{\mathrm{total}}
    ={}&
    B_\zeta^X(f,\mu)
   +
    \sum_{a\in\{\mathrm L,\mathrm E,\mathrm O\}}
    \mathcal A_a B_a^{(0)}.
\end{aligned}
    \label{eq:bispectrum_with_nuisance_templates}
\end{equation}
Here the three template shapes $B_a^{(0)}$ are independent of $\mu$.
We impose no external priors on their amplitudes.

To marginalize over these amplitudes,
we define the template Gram matrix
\begin{equation}
    G_{ab}
    \equiv
    \langle B_a^{(0)},B_b^{(0)}\rangle_B,
    \qquad
    a,b\in\{\mathrm L,\mathrm E,\mathrm O\}.
    \label{eq:template_gram_matrix}
\end{equation}
For an arbitrary bispectrum $B$, its component
orthogonal to the template space is
\begin{equation}
\begin{aligned}
    \mathsf P_\perp B
    \equiv{}&
    B-\sum_{a,b}
    B_a^{(0)}(G^{-1})_{ab}
    \langle B_b^{(0)},B\rangle_B.
\end{aligned}
    \label{eq:template_projection}
\end{equation}
The sums run over the three comparison templates.
By construction,
we have
\begin{equation}
    \langle B_a^{(0)},\mathsf P_\perp B\rangle_B=0,
    \qquad
    a\in\{\mathrm L,\mathrm E,\mathrm O\}.
    \label{eq:template_projection_orthogonality}
\end{equation}
The inverse Gram matrix accounts for the mutual
overlaps among the templates.
They are therefore projected out jointly.

The Fisher matrix after marginalizing over
the three template amplitudes is
\begin{equation}
    F_{ij}^{X,\perp}
    =
    \left\langle
        \mathsf P_\perp
        \frac{\partial B_\zeta^X}{\partial\theta_i},
        \mathsf P_\perp
        \frac{\partial B_\zeta^X}{\partial\theta_j}
    \right\rangle_B.
    \label{eq:template_marginalized_fisher_matrix}
\end{equation}
This expression is the Schur complement
of the template-amplitude block in the full
Fisher matrix.
Both the amplitude derivative and the mass derivative
are projected onto the same orthogonal complement.

The covariance of the remaining parameters is
\begin{equation}
    \Sigma^{X,\perp}
    =
    \bigl(F^{X,\perp}\bigr)^{-1},
    \label{eq:template_marginalized_covariance}
\end{equation}
with marginalized uncertainties
\begin{equation}
    \sigma_f^{X,\perp}
    =
    \sqrt{\Sigma_{ff}^{X,\perp}},
    \qquad
    \sigma_\mu^{X,\perp}
    =
    \sqrt{\Sigma_{\mu\mu}^{X,\perp}}.
    \label{eq:template_marginalized_errors}
\end{equation}
In particular, $\sigma_\mu^{X,\perp}$
includes marginalization over the exchange amplitude
as well as the three template amplitudes.

For a given fiducial mass, the residual signal-to-noise ratio
is defined by
\begin{equation}
    \left(\frac{S}{N}\right)_\perp^2
    =
    \left\langle
        \mathsf P_\perp B_\zeta^X,
        \mathsf P_\perp B_\zeta^X
    \right\rangle_B.
    \label{eq:residual_signal_to_noise}
\end{equation}
It measures the component of the exchange signal that cannot
be reproduced by any linear combination of the comparison
templates.

\subsection{Amplitude--mass degeneracy}
\label{sec:mass_amplitude_alignment}

The mass sensitivity depends on how well a change
in mass can be distinguished from a change in the
overall amplitude $f$ of the bispectrum.
To quantify this degeneracy, we define
\begin{equation}
    r_{f\mu}^X
    \equiv
    \frac{
        F_{f\mu}^X
    }{
        \sqrt{F_{ff}^X F_{\mu\mu}^X}
    }.
    \label{eq:amplitude_mass_alignment}
\end{equation}
This is the cosine between the amplitude
and mass derivatives in the bispectrum inner product.
Its magnitude approaches unity when the two
derivatives become proportional.

Using Eq.~\eqref{eq:amplitude_marginalized_mass_information},
the marginalized mass information can be written as
\begin{equation}
    F_{\mu\mu}^{X,\mathrm{marg}}
    =
    F_{\mu\mu}^X
    \left[1-(r_{f\mu}^X)^2\right].
    \label{eq:mass_information_alignment}
\end{equation}
The corresponding mass uncertainty is
\begin{equation}
    \sigma_\mu^X
    =
    \frac{1}{
        \sqrt{F_{\mu\mu}^X}
        \sqrt{1-(r_{f\mu}^X)^2}
    }.
    \label{eq:mass_error_alignment}
\end{equation}
Thus, even if the bispectrum changes strongly with mass,
the mass can remain poorly constrained if that change can be
mimicked by a simple rescaling of the overall amplitude.

The same interpretation applies after marginalizing over the
comparison templates. In this case, $F^X$ is replaced by
$F^{X,\perp}$, and the corresponding alignment
$r_{f\mu}^{X,\perp}$ is evaluated between the projected amplitude and mass derivatives
in the same manner as Eq.~\eqref{eq:amplitude_mass_alignment}.

To compare the mass sensitivity at a fixed
signal-to-noise ratio, we also define
\begin{equation}
\begin{aligned}
    \mathcal Q_X
    &\equiv
    \sigma_\mu^X
    \left(\frac{S}{N}\right)_{\mathrm{full}}
   =
    |f|
    \sqrt{
        \frac{F_{ff}^X}{
            F_{\mu\mu}^{X,\mathrm{marg}}
        }
    }.
\end{aligned}
    \label{eq:mass_precision_fixed_signal_to_noise}
\end{equation}
For a nonzero fiducial amplitude,
$F_{ff}^X$ is independent of $f$,
whereas $F_{f\mu}^X$ and $F_{\mu\mu}^X$
scale as $f$ and $f^2$, respectively.
Consequently, $\mathcal Q_X$ is independent
of the overall signal amplitude.
A smaller $\mathcal Q_X$ corresponds to
a more precise mass measurement
at the same full signal-to-noise ratio.

For the forecasts including comparison-template
marginalization, we similarly define
\begin{equation}
    \mathcal Q_X^\perp
    \equiv
    \sigma_\mu^{X,\perp}
    \left(\frac{S}{N}\right)_{\mathrm{full}}.
    \label{eq:projected_mass_precision_fixed_signal_to_noise}
\end{equation}
We use the full signal-to-noise ratio in both
definitions to compare the mass uncertainties
for the same underlying exchange signal.
The residual signal-to-noise ratio
$(S/N)_\perp$ separately characterizes
the component distinguishable from
the comparison templates.

These diagnostics probe the mass dependence of the full exchange bispectrum, including both its smooth and oscillatory contributions.

\subsection{Detection and mass-measurement thresholds}
\label{sec:detection_mass_thresholds}
We distinguish the amplitude required to identify
an exchange contribution from that required
to constrain its mass parameter.
At each fiducial mass, we adopt the
following
benchmark criteria:
\begin{equation}
    \left(\frac{S}{N}\right)_\perp \geq 5,
    \qquad
    \frac{\sigma_\mu^{X,\perp}}{\mu}\leq 0.1.
    \label{eq:detection_mass_criteria}
\end{equation}
The first criterion uses the residual signal
after marginalizing over the comparison templates.
The second requires a ten-percent local measurement
of $\mu$, with both the exchange amplitude
and the comparison-template amplitudes marginalized.

At fixed $\mu$, the signal-to-noise ratio
and mass uncertainty scale with
$f_{\mathrm{NL}}^{X,\mathrm{ref}}$ as
\begin{equation}
\begin{aligned}
    \left(\frac{S}{N}\right)_\perp(f,\mu)
    &=
    |f|
    \left(\frac{S}{N}\right)_\perp(1,\mu),
    \\
    \sigma_\mu^{X,\perp}(f,\mu)
    &=
    \frac{
        \sigma_\mu^{X,\perp}(1,\mu)
    }{|f|},
\end{aligned}
    \label{eq:amplitude_scaling_of_sensitivity}
\end{equation}
where $f=f_{\mathrm{NL}}^{X,\mathrm{ref}}\neq0$.
The arguments $(1,\mu)$ denote evaluation
at unit reference amplitude and the same fiducial mass.

The minimum amplitude magnitudes satisfying
the two criteria are therefore
\begin{equation}
\begin{aligned}
    f_{\mathrm{det}}^X(\mu)
    &=
    \frac{5}{
        (S/N)_\perp(1,\mu)
    },
    \\
    f_{\mathrm{mass}}^X(\mu)
    &=
    \frac{
        \sigma_\mu^{X,\perp}(1,\mu)
    }{0.1\,\mu}.
\end{aligned}
    \label{eq:detection_mass_amplitude_thresholds}
\end{equation}
To satisfy both criteria, the required amplitude is
\begin{equation}
    |f|\geq f_{\mathrm{both}}^X(\mu)
    \equiv
    \max\left[
        f_{\mathrm{det}}^X(\mu),
        f_{\mathrm{mass}}^X(\mu)
    \right].
    \label{eq:combined_amplitude_threshold}
\end{equation}

These thresholds quantify different aspects
of the signal.
A measurable residual bispectrum can still provide
a weak mass constraint if the mass dependence
is largely absorbed by the freely varying amplitudes.
Conversely, a favorable mass sensitivity
at fixed signal-to-noise ratio does not ensure
that the signal is sufficiently large
at a specified reference amplitude.

\subsection{Numerical implementation}
\label{sec:numerical_implementation}

For the numerical forecasts in the weak-mixing regime,
we evaluate the SE, DE, and TE shapes uniformly using
the mixed-propagator representations given
in Appendix~\ref{app:mixed_propagator}. For SE and DE, the
independent analytic representations presented in
Secs.~\ref{sec:single_exchange} and~\ref{sec:double_exchange}
are used as cross-checks of the numerical implementation.
After rotating the time contour, the remaining integrals are
evaluated by Gauss--Legendre quadrature on subdivided intervals
in $\ln T$.
To reduce the cost of repeated evaluations,
we interpolate the real and imaginary parts
of $\sqrt{w}E_\mu(w)$ as functions of $\ln w$.
The interpolation data are computed
from the explicit special-function expression
with increased working precision where
large cancellations occur. 

The momentum integrals are performed on the ordered
triangle domain of
Eq.~\eqref{eq:ordered_triangle_domain}.
We subdivide the $x$ interval to resolve
the squeezed region and apply Gauss--Legendre
quadrature in both $x$ and $y$.
The exchange shapes, comparison templates,
and mass derivatives are evaluated on a common
triangle grid.
The survey dependence enters through
the weight $W_K(x)$.

The mass derivative is evaluated using
a centered finite difference,
\begin{equation}
\begin{aligned}
    &\partial_\mu S_X^{\mathrm{raw}}(k_i;\mu)
    \\
    &\quad\simeq
    \frac{
        S_X^{\mathrm{raw}}(k_i;\mu+\Delta\mu)
        -
        S_X^{\mathrm{raw}}(k_i;\mu-\Delta\mu)
    }{2\Delta\mu}.
\end{aligned}
    \label{eq:numerical_mass_derivative}
\end{equation}
We use $\Delta\mu=0.005$ as the default step.
At $\mu=1$ and representative momentum configurations,
the step dependence is checked against
$\Delta\mu=0.01$ and $0.0025$,
and we confirm that the numerical derivatives are insensitive to the choice of step size. 
For DE and TE, the common mass parameter
of all internal massive propagators
is varied simultaneously.

The numerical implementation and convergence tests,
including independent comparisons with the analytic
SE and DE representations, are summarized in
Appendix~\ref{app:validation}.
The numerical implementation for the strong-mixing
analysis is described separately in
Appendix~\ref{app:strong_mixing}.

\section{Results}
\label{sec:results}

We first compare the momentum dependence of the
exchange bispectra for a fixed mass.
We then examine the joint amplitude and mass constraints,
including the effect of marginalizing over the
comparison templates, and their dependence on the
fiducial mass. We subsequently extend the analysis to nonperturbative
quadratic mixing and examine the impact of secondary
non-Gaussianity and the dependence on the maximum baseline.

\subsection{Shape overlaps}
\label{sec:shape_overlaps}

\begin{figure*}[t]
    \centering
    \includegraphics[width=\textwidth]
    {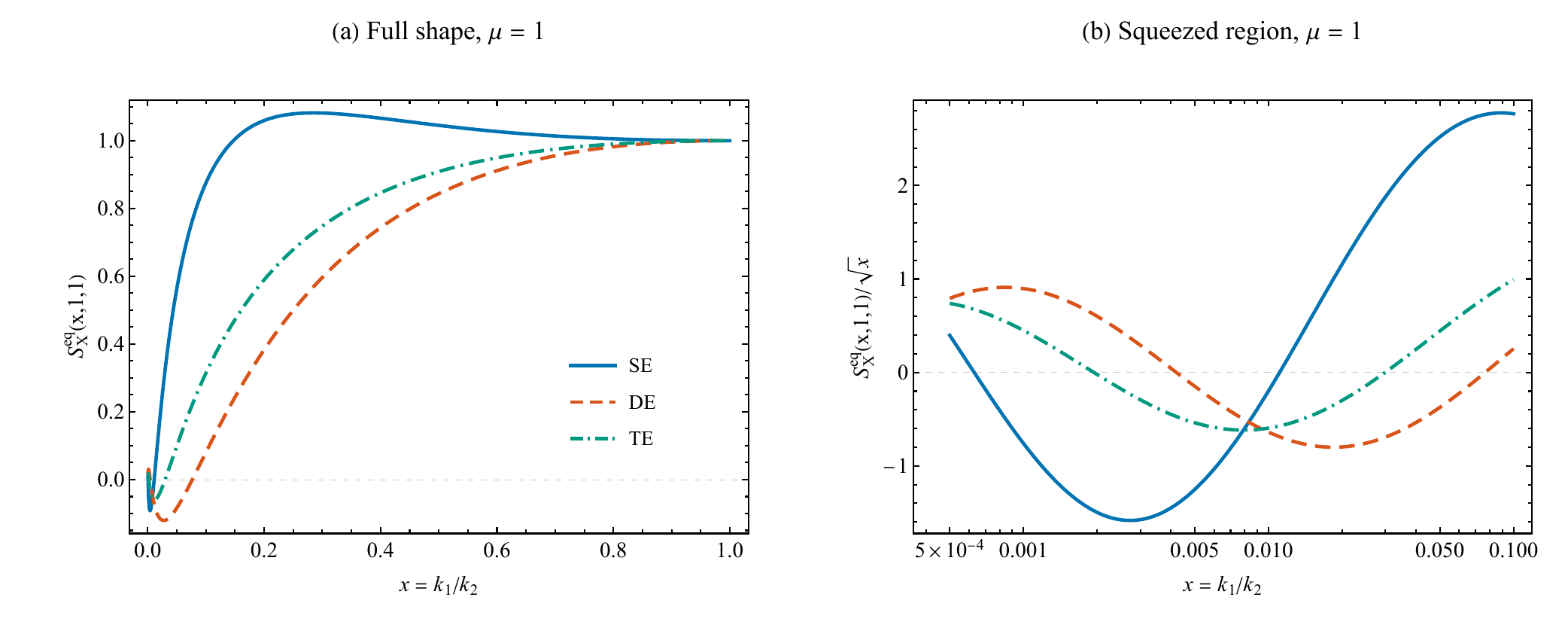}
    \caption{
    Equilateral-normalized exchange shapes~\eqref{eq:equilateral_normalized_shape} at $\mu=1$
    along the isosceles configurations $(x,1,1)$.
    Left: the shapes over the full isosceles range
    admitted by the constant-cutoff benchmark.
    Right: the squeezed region, with the shapes divided
    by $\sqrt{x}$ to clearly display their oscillatory dependence.
    Colors distinguish the SE, DE, and TE shapes as indicated
    in the legend.
    The equilateral normalization is used only
    for this fixed-mass shape comparison.
    }
    \label{fig:exchange_shape_slices_mu1}
\end{figure*}

For the fixed-mass comparison, we take $\mu=1$
and use the constant-cutoff benchmark with
$k_{\max}=10\,\mathrm{Mpc}^{-1}$ and
$\epsilon=5\times10^{-4}$.
The cosines are evaluated using the dimensionless
inner product of
Eq.~\eqref{eq:dimensionless_shape_inner_product}.
We use the equilateral-normalized exchange shapes
$S_X^{\mathrm{eq}}$ defined in
Eq.~\eqref{eq:equilateral_normalized_shape}.
This fixes their signs by requiring
$S_X^{\mathrm{eq}}(1,1,1)=1$.

Figure~\ref{fig:exchange_shape_slices_mu1}
shows the exchange shapes along the isosceles
configurations $(k_1,k_2,k_3)=(x,1,1)$,
illustrating their momentum dependence. On the other hand, the following analysis of shape
overlaps includes the entire allowed triangle domain.

Table~\ref{tab:shape_overlaps_mu1}
summarizes the mutual overlaps among the three exchange
shapes and their overlaps with the clock~\cite{Meerburg:2016zdz} and standard
primordial templates.
The exchange shapes are strongly correlated with one another:
their pairwise cosines range from approximately $0.965$
to $0.996$ at this mass and with this integration weight.

\begin{table*}[t]
    \centering
    \caption{
    Shape cosines~\eqref{eq:shape_cosine_dimensionless} at $\mu=1$ for the constant-cutoff benchmark
    with $\epsilon=5\times10^{-4}$.
    The exchange shapes are equilateral normalized.
    The clock template is evaluated at the same mass,
    with the fixed phase and envelope specified in
    Sec.~\ref{sec:shape_comparison}.
    Values are rounded to three decimal places.
    }
    \label{tab:shape_overlaps_mu1}
    \begin{tabular}{lccccccc}
        \hline\hline
        $X$
        & SE & DE & TE
        & Clock & Local & Equilateral & Orthogonal \\
        \hline
        SE\,\,
        &\,\, 1.000 &\,\, 0.965 &\,\, 0.985
        &\,\, 0.261 &\,\, 0.511 & 0.902 & $-0.231$ \\
        DE\,\,
        &\,\, 0.965 &\,\, 1.000 &\,\, 0.996
        &\,\, 0.082 &\,\, 0.404 & 0.959 & $-0.020$ \\
        TE\,\,
        &\,\, 0.985 &\,\, 0.996 &\,\, 1.000
        &\,\, 0.145 &\,\, 0.445 & 0.945 & $-0.097$ \\
        \hline\hline
    \end{tabular}
\end{table*}

All three exchange shapes overlap strongly with
the equilateral shape, with the cosines ranging
from $0.90$ to $0.96$.
Their overlaps with the specified clock template
are considerably smaller, ranging from approximately
$0.08$ to $0.26$. The small full-domain overlaps do not imply an absence
of clock-like behavior in the squeezed limit.
Restricting the overlap integral to squeezed configurations
substantially increases the correlation with the clock
template.
For $x<0.2$, the cosines between the clock template
and the three exchange shapes (SE, DE, and TE) are
approximately $0.93$, $0.82$, and $0.91$, respectively,
while for the more strongly squeezed region $x<0.1$
they become approximately $0.90$, $0.43$, and $0.98$.
These restricted overlaps are sensitive to the chosen momentum domain, as well as to the fixed phase and envelope of the clock template. In particular, the exchange shapes used in these comparisons are the complete bispectra, including both oscillatory and non-oscillatory contributions, rather than an isolated clock component. Moreover, no optimization over the clock phase is performed. The resulting cosines should therefore be regarded as measures of agreement with the specified clock template, rather than as direct measures of the significance of the oscillatory signal itself.

The large overlaps with the equilateral template
motivate the joint marginalization described in
Sec.~\ref{sec:template_marginalization}.
The residual signal depends on the space spanned
by the three standard primordial templates,
including their mutual correlations,
and cannot be inferred from the individual
cosines alone.

Likewise, the large mutual overlaps among the exchange shapes at a fixed mass do not, by themselves, determine how accurately the mass can be measured.
The mass sensitivity instead depends on how the bispectrum changes with $\mu$ and on the part of this change that cannot be absorbed by an overall amplitude rescaling or by the comparison templates. We examine these constraints next.

\subsection{Comparison with the squeezed-clock forecast}
\label{sec:clock_forecast_comparison}

\begin{figure}[t]
    \centering
    \includegraphics[width=\columnwidth]
    {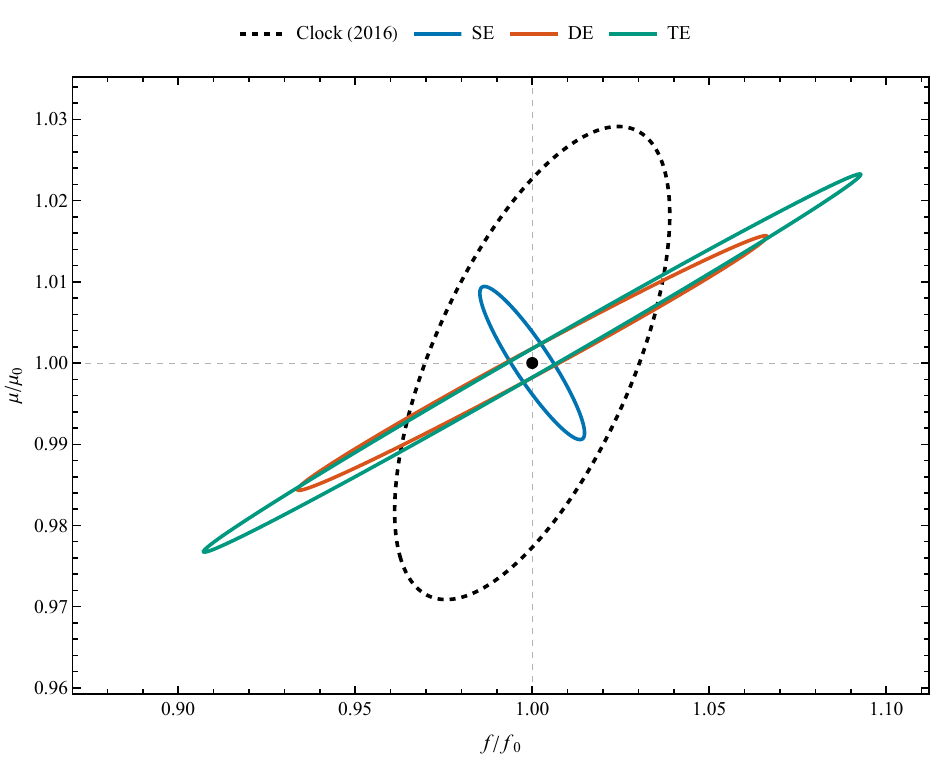}
    \caption{
   Joint amplitude--mass Fisher contours at $\mu_0=1$
    for the squeezed-clock template of
    Ref.~\cite{Meerburg:2016zdz} and the full SE, DE,
    and TE bispectra.
    The fiducial amplitude is unity in each respective
    amplitude convention, and the comparison-template
    amplitudes are held fixed.
    Contours show the joint $68\%$ confidence regions.  The horizontal coordinate denotes the amplitude
    relative to its fiducial value, while the vertical
    coordinate is $\mu/\mu_0$.
    Because the clock and full-exchange amplitudes use
    different normalization conventions, their horizontal
    widths should not be interpreted as a direct comparison
    of a common physical amplitude.
    }
    \label{fig:clock_vs_full_mu1}
\end{figure}

Before turning to the mass dependence of the full
exchange forecasts, we compare directly with the
squeezed-clock template of
Ref.~\cite{Meerburg:2016zdz}.
We use the same $100\,\mathrm{km}$ baseline benchmark 
as done in \cite{Meerburg:2016zdz}
and consider the joint amplitude--mass Fisher matrix at the representative fiducial mass $\mu_0=1$.
No additional local, equilateral, or orthogonal template amplitudes are varied in this comparison.

In the rest of this section, except 
Sec.~\ref{sec:baseline_dependence}, we assume the $100\,\mathrm{km}$ baseline for our analysis. The effects of the reduction of the maximum baseline on our forecasts will be discussed in Sec.~\ref{sec:baseline_dependence}. The impact of the secondary non-Gaussianity will also be investigated in Sec.~\ref{sec:secondary_ng}.

Figure~\ref{fig:clock_vs_full_mu1}
shows the resulting $\Delta\chi^2=2.30$ Fisher contours
for the 2016 clock template and the full SE, DE, and TE
bispectra.
For the clock template, we retain the original amplitude
normalization of Ref.~\cite{Meerburg:2016zdz}, while the
exchange amplitudes use the reference convention of
Eq.~\eqref{eq:reference_amplitude_definition}.
The horizontal coordinate is therefore expressed as the amplitude relative to its fiducial value in each convention.

The comparison shows that replacing the squeezed-clock
template by the full exchange shapes alters not only the forecasted mass sensitivity but also the structure
of the amplitude--mass degeneracy.
In particular, the full-shape forecasts probe mass
dependence over the entire physical triangle domain,
whereas the clock template is designed to isolate the
squeezed oscillatory behavior.
This directly provides a difference in expected constraints, which has been already indicated by the modest full-domain shape overlaps in Table~\ref{tab:shape_overlaps_mu1}.

\subsection{Joint amplitude and mass constraints}
\label{sec:joint_amplitude_mass_constraints}
\begin{figure*}[!t]
    \centering
    \includegraphics[width=\textwidth] {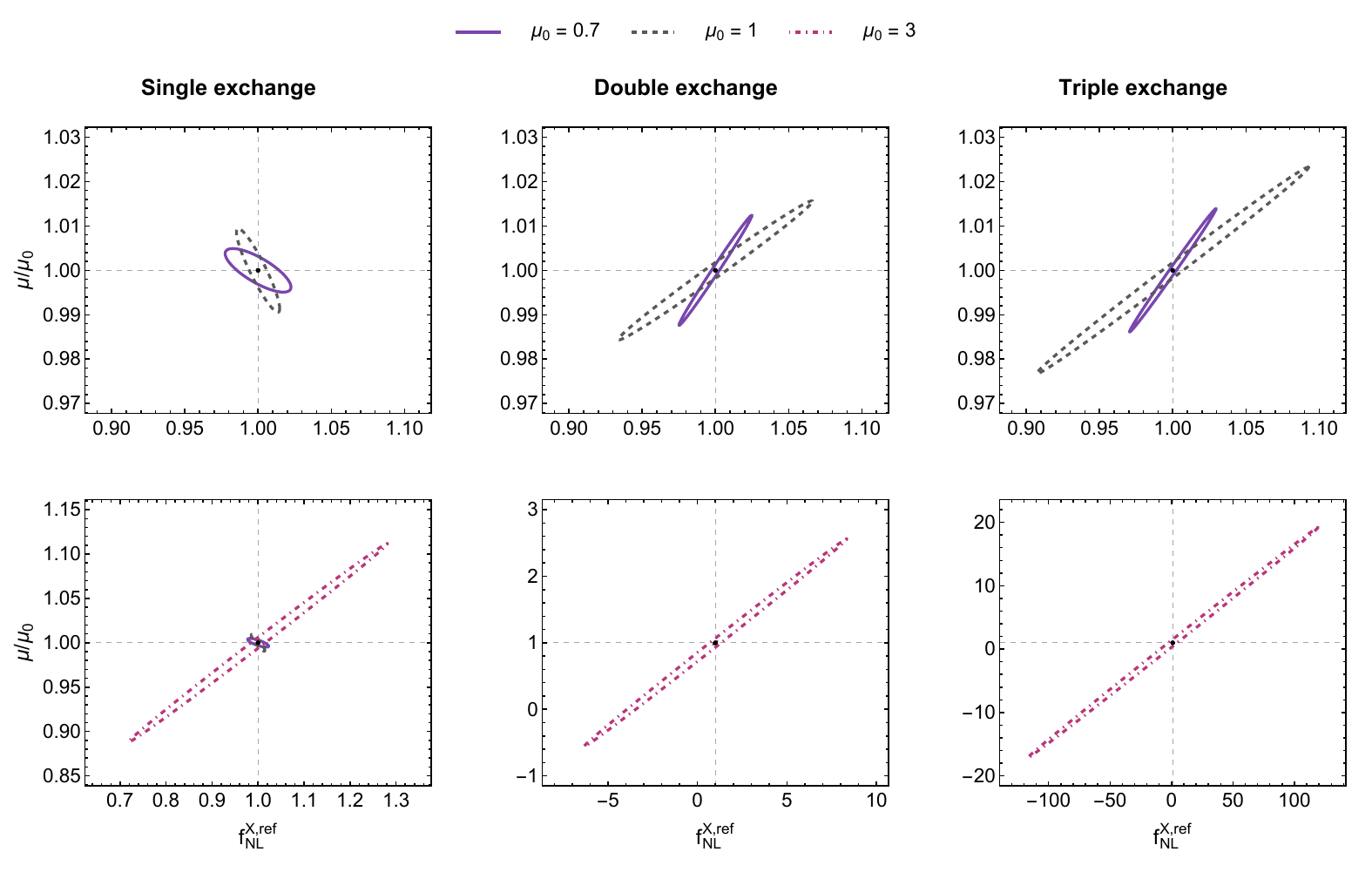}
   
    \caption{
    Joint amplitude--mass Fisher ellipses for the
SE, DE, and TE bispectra with fiducial reference amplitude
$f_{\mathrm{NL}}^{X,\mathrm{ref}}=1$.
The comparison-template amplitudes are held fixed.
Contours are shown for $\mu_0=0.7$, $1$, and $3$ and
represent the joint $68\%$ confidence regions,
where the vertical coordinate is $\mu/\mu_0$.
The upper row enlarges the $\mu_0=0.7$ and $1$ contours,
while the lower row includes all three fiducial masses.    }
    \label{fig:amplitude_mass_ellipses}
\end{figure*}

We now focus on the joint amplitude and mass constraints for
the full exchange signals.
Each exchange topology is considered separately,
with fiducial reference amplitude
$f_{\mathrm{NL}}^{X,\mathrm{ref}}=1$.
We first hold the comparison-template amplitudes fixed
and subsequently examine the effect of marginalizing
over them.

Figure~\ref{fig:amplitude_mass_ellipses}
shows the Fisher ellipses at the representative
fiducial masses $\mu_0=0.7$, $1$, and $3$.
In the figure, contours are shown for the normalized
mass $\mu/\mu_0$ to compare the fractional mass
uncertainties.
The reference normalization $s_X^{\mathrm{ref}}$ is kept fixed
as the fiducial mass is varied, so that both the overall magnitude
and the momentum dependence of the raw bispectrum retain their
physical mass dependence.

At the two smaller fiducial masses, all three topologies
allow a relatively precise local determination of the mass.
The constraints deteriorate rapidly toward larger mass,
with the degradation becoming particularly severe for
DE and TE.
This trend reflects both the reduction of the signal
strength and the stronger degeneracy between the
amplitude and mass.

Table~\ref{tab:joint_constraints_mu1}
summarizes the marginalized parameter uncertainties
at $\mu_0=1$, with and without comparison-template
marginalization.
When the comparison-template amplitudes are held fixed,
the fractional uncertainties on $\mu$ are approximately
$0.62\%$, $1.03\%$, and $1.53\%$ for SE, DE, and TE,
respectively, with SE providing the most precise
mass determination.

At $\mu_0=1$, the SE parameters are negatively
correlated, whereas DE and TE exhibit strong
positive correlations.
The marginalized mass information is controlled
by the component of the mass derivative that
cannot be absorbed into an overall amplitude change.

\begin{table}[t]
    \centering
    \caption{
    Marginalized parameter uncertainties at
    $\mu_0=1$ and
    $f_{\mathrm{NL}}^{X,\mathrm{ref}}=1$,
    with the local, equilateral, and orthogonal
    template amplitudes held fixed (left)
    or marginalized jointly without external
    priors (right).
    Values are rounded to three significant figures.
    }
    \label{tab:joint_constraints_mu1}
    \begin{tabular}{lcccc}
        \hline\hline
        & \multicolumn{2}{c}{Templates fixed}
        & \multicolumn{2}{c}{Templates marginalized} \\
        \cline{2-3}\cline{4-5}
        $X$ &
        $\sigma_f^X$ &
        $\sigma_\mu^X$ &
        $\sigma_f^{X,\perp}$ &
        $\sigma_\mu^{X,\perp}$ \\
        \hline
        SE\,\, & $9.75\times10^{-3}$\,\, & $6.21\times10^{-3}$\,\,
           & $9.16\times10^{-2}$\,\, & $1.02\times10^{-2}$ \\
        DE\,\, & $4.37\times10^{-2}$\,\, & $1.03\times10^{-2}$\,\,
           & $1.27\times10^{-1}$\,\, & $4.81\times10^{-2}$ \\
        TE\,\, & $6.12\times10^{-2}$\,\, & $1.53\times10^{-2}$\,\,
           & $1.80\times10^{-1}$\,\, & $7.16\times10^{-2}$ \\
        \hline\hline
    \end{tabular}
\end{table}

We next allow the amplitudes of the local, equilateral,
and orthogonal templates to vary simultaneously with
the exchange amplitude and mass.
We use the joint projection described in
Sec.~\ref{sec:template_marginalization},
with no external priors on the template amplitudes.
The survey configuration and fiducial exchange
amplitude remain unchanged.

As shown in Table~\ref{tab:joint_constraints_mu1},
relative to the forecasts with fixed comparison-template
amplitudes, the marginalized amplitude uncertainties
increase by factors of approximately
$9.4$, $2.9$, and $2.9$ for SE, DE, and TE,
respectively, while the marginalized mass uncertainties
increase by factors of approximately
$1.64$, $4.66$, and $4.67$, respectively.
Interestingly, template marginalization 
for SE
leads to the largest relative increase in the amplitude uncertainty
but the smallest relative increase
in its mass uncertainty.
This shows that marginalization over the comparison
templates affects the amplitude and mass constraints
differently.

\subsection{Mass dependence and amplitude--mass degeneracy}
\label{sec:mass_dependence}
\begin{figure*}[!t]
    \centering
     \includegraphics[width=\textwidth]
    {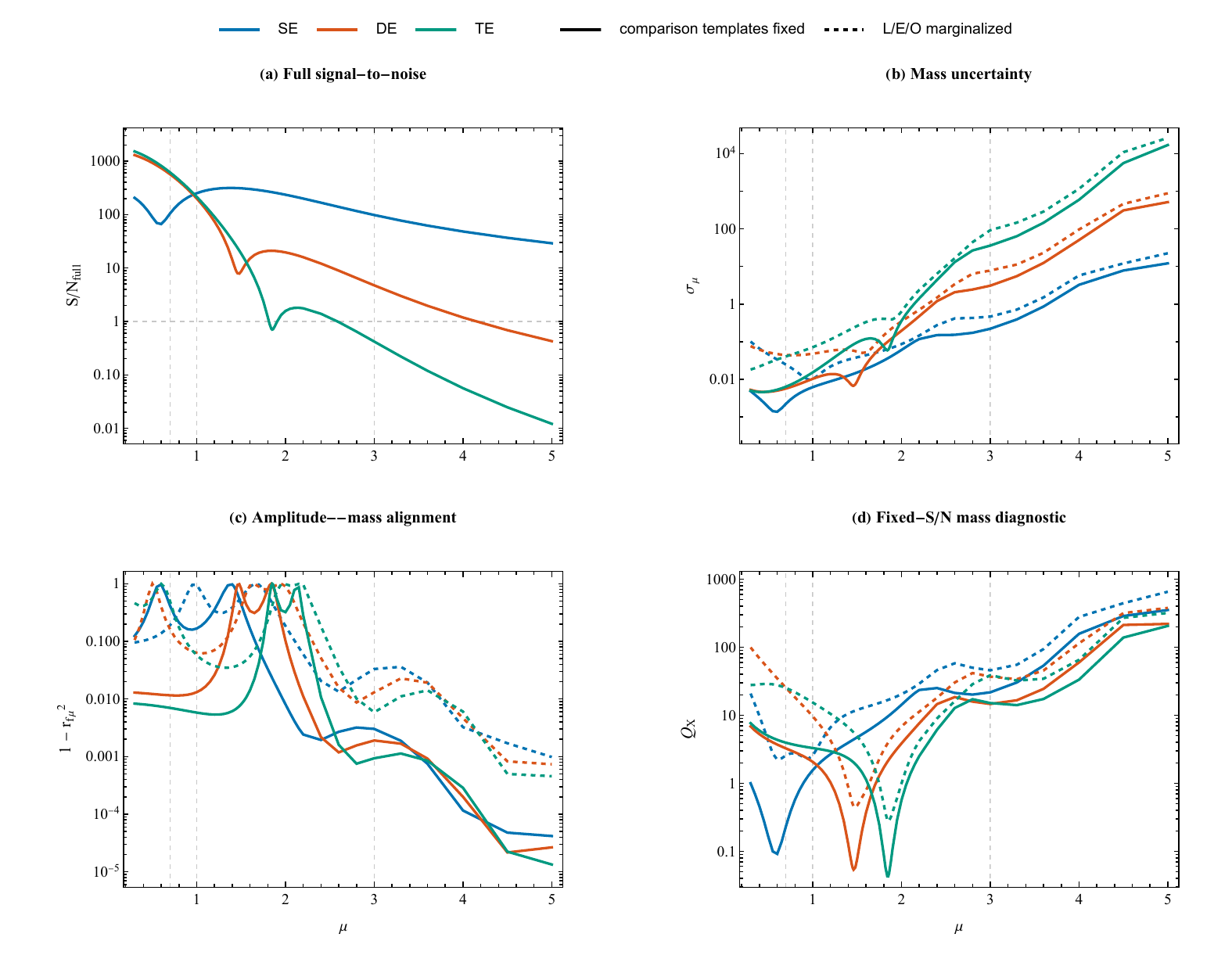}
    \caption{
    Mass dependence of the SE, DE, and TE forecasts.
    The reference amplitude is fixed to
$f_{\mathrm{NL}}^{X,\mathrm{ref}}=1$.
    Panel (a) shows the full signal-to-noise ratio.
    Panels (b)--(d) show the marginalized mass
    uncertainty, the amplitude--mass alignment
    factor, and the mass uncertainty normalized
    to the full signal-to-noise ratio.
    Solid curves hold the comparison-template
    amplitudes fixed, while dashed curves include
    joint marginalization over the local,
    equilateral, and orthogonal amplitudes.
    Both $\mathcal Q_X$ and $\mathcal Q_X^\perp$
    use $(S/N)_{\mathrm{full}}$ in their definitions.
    }
    \label{fig:mass_dependence}
\end{figure*}

We next examine how the signal strength and mass
sensitivity vary with the fiducial mass.
We keep the reference amplitude
$f_{\mathrm{NL}}^{X,\mathrm{ref}}=1$ fixed.
The reference normalization $s_X^{\mathrm{ref}}$
is unchanged as $\mu$ varies.

To separate changes in signal strength from those in mass sensitivity at a fixed signal-to-noise ratio, we use the quantities
$\mathcal Q_X$ and $\mathcal Q_X^\perp$
defined in Eqs.~\eqref{eq:mass_precision_fixed_signal_to_noise} and~\eqref{eq:projected_mass_precision_fixed_signal_to_noise}.
Both are normalized using the full signal-to-noise
ratio of the underlying exchange bispectrum.
Their comparison therefore measures the effect of
template marginalization at the same full signal
strength.

Figure~\ref{fig:mass_dependence}
organizes these comparisons into the full
signal-to-noise ratio, the marginalized mass
uncertainty, the amplitude--mass alignment,
and the fixed-signal-to-noise diagnostic.
The alignment factor
$1-(r_{f\mu}^X)^2$,
where $r_{f\mu}^X$ is defined in  Eq.~\eqref{eq:amplitude_mass_alignment},
quantifies the fraction of the
conditional mass information that remains after
marginalizing over the exchange amplitude.
For the template-marginalized forecasts,
the corresponding quantity
$1-(r_{f\mu}^{X,\perp})^2$
is evaluated from the projected Fisher matrix.

As shown in panel~(d) of Fig.~\ref{fig:mass_dependence},
$\mathcal Q_X$ exhibits a strongly nonmonotonic
dependence on $\mu$ for each exchange topology.
In particular, the relative ordering of $\mathcal Q_X$
among the three topologies changes with the fiducial mass.
For example, with the comparison-template amplitudes
held fixed, at $\mu=1$ we find
$\mathcal Q_X\simeq1.56$, $2.06$, and $3.29$
for SE, DE, and TE, respectively, whereas at
$\mu=3$ the corresponding values are
$21.7$, $14.6$, and $15.1$.
Thus, at a fixed full signal-to-noise ratio,
SE provides the most precise mass determination
at $\mu=1$, whereas DE does so at $\mu=3$.

At fixed reference amplitude, however, SE retains
the smallest marginalized mass uncertainty
among the three topologies at $\mu=3$, as seen in
panel (b) of Fig.~\ref{fig:mass_dependence}.
Its larger full signal-to-noise ratio compensates
for its larger $\mathcal Q_X$.
A comparison based on $\mathcal Q_X$ alone therefore
does not determine the absolute mass precision
for a specified reference amplitude.

In interpreting the mass dependence, a small value
of $\mathcal Q_X$ or $\mathcal Q_X^\perp$ indicates
a precise local determination of $\mu$ at a specified
full signal-to-noise ratio.
It does not by itself imply a large bispectrum
at fixed reference amplitude.
The signal strength and the mass sensitivity must
therefore be combined when determining the amplitude
required for detection or for a specified fractional
mass precision.
We consider these requirements 
in the next subsection.

\subsection{Required amplitudes for detection and mass measurement}
\label{sec:required_amplitudes}

\begin{figure*}[t]
    \centering
\includegraphics[width=\textwidth]
 {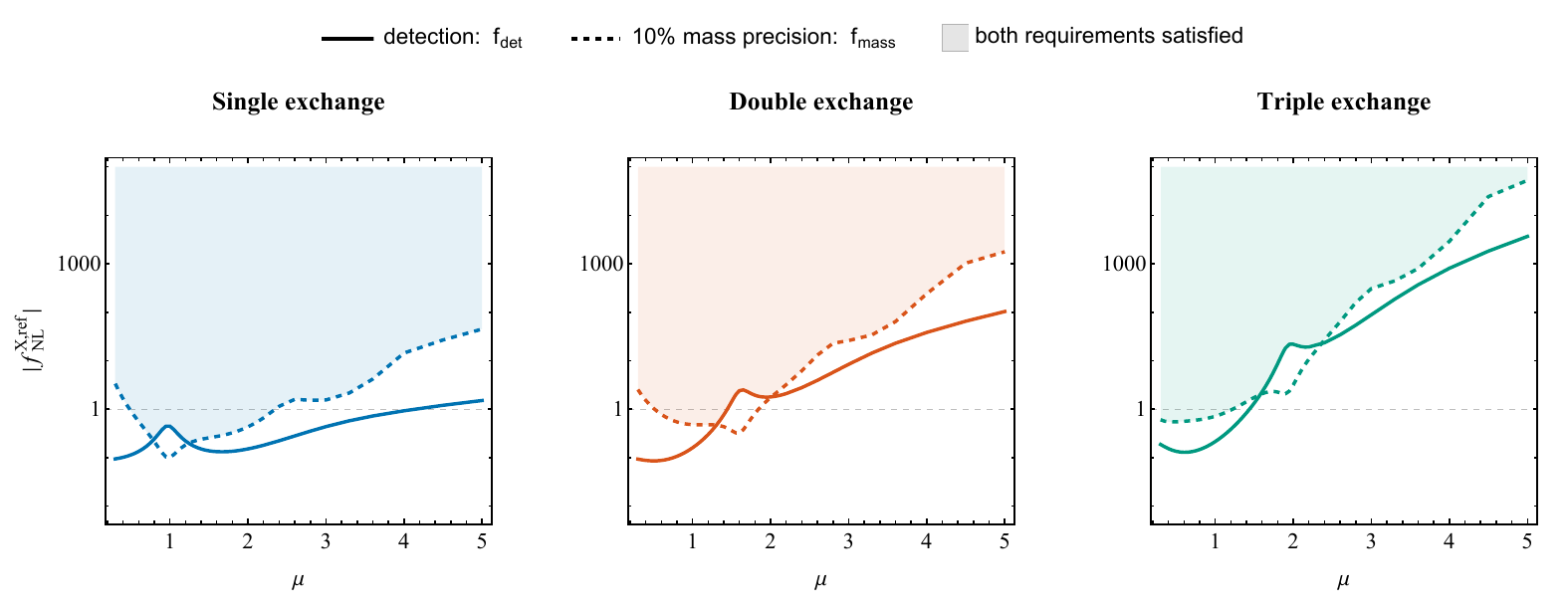}
    
    \caption{
    Reference-amplitude magnitudes required for
    detection and mass measurement.
    The panels show SE, DE, and TE separately.
    Solid curves give the threshold for
    $(S/N)_\perp\geq5$, while dashed curves give
    the threshold for a ten-percent local
    measurement of $\mu$.
    The shaded region satisfies both requirements.
    The local, equilateral, and orthogonal
    template amplitudes are marginalized jointly
    without external priors.
    }
    \label{fig:required_amplitudes}
\end{figure*}

We translate the forecast sensitivities
into the reference amplitudes required for detection
and mass measurement.
We use the criteria of
Sec.~\ref{sec:detection_mass_thresholds}:
a residual signal-to-noise ratio of at least five,
and a marginalized fractional uncertainty
$\sigma_\mu^{X,\perp}/\mu\leq0.1$.
The local, equilateral, and orthogonal template
amplitudes are marginalized without external priors.

Figure~\ref{fig:required_amplitudes} presents the
required reference-amplitude magnitudes as a function
of mass.
For a fixed mass value, the larger of the detection
and mass-measurement thresholds sets the minimum
amplitude required to satisfy both criteria.
The shaded region therefore corresponds to
$|f_{\mathrm{NL}}^{X,\mathrm{ref}}|
\geq f_{\mathrm{both}}^X(\mu)$.
Which of the two requirements sets the limiting
amplitude changes with both the exchange topology
and the fiducial mass.

For example, at $\mu=1$, the detection requirement
is more restrictive for SE, whereas the mass-precision
requirement sets the larger threshold for DE and TE.
This illustrates that a signal that is easier to detect
does not necessarily allow a more precise mass
determination.

These thresholds are expressed in the fixed
reference-amplitude convention of
Eq.~\eqref{eq:reference_amplitude_definition}.
They retain the mass dependence of the raw
bispectra and are not based on an equilateral
renormalization at each mass.
The detection criterion is a fixed-mass residual
signal-to-noise criterion and should not be interpreted
as a global discovery significance after scanning over
the mass parameter.
The mass-precision criterion likewise uses the
local Fisher approximation around the fiducial mass.
The ten-percent target refers specifically to
$\mu$; conversion to an uncertainty on $m/H$
follows from Eq.~\eqref{eq:mass_parameter}.

\subsection{Extension to strong mixing}
\label{sec:strong_mixing}

The analysis above treats the quadratic mixing
$\rho\dot\phi\sigma$ perturbatively.
As an extension, we examine how the mass-spectroscopy
diagnostics change when this mixing is instead treated
nonperturbatively.
We follow the exact strong-mixing formalism of
Refs.~\cite{Huenupi:2026abj,Huenupi:2026aqc,Wang:2026lff,
Pinol:2026xnl,Pinol:2026hey,Belrhali:2026uxn},
in which the quadratic mixing is included in the linear
theory and curvature--isocurvature transfer is resummed
to all orders.
Strongly mixed multifield correlators can also be computed
numerically using the cosmological-flow formalism and its
public implementation CosmoFlow
\cite{Werth:2023pfl,Pinol:2023flow,Werth:2024CosmoFlow}.

We introduce the dimensionless mixing parameter 
as follows:
\begin{equation}
    \lambda\equiv\frac{\rho}{H}.
    \label{eq:strong_mixing_lambda}
\end{equation}
With the mass convention of
Eq.~\eqref{eq:mass_parameter}, the oscillation frequency
of the massive mode is characterized by
\begin{equation}
    \mu_{\rm eff}
    =
    \sqrt{
        \frac{m^2}{H^2}
        +\lambda^2
        -\frac94
    }.
    \label{eq:strong_mixing_mu_eff}
\end{equation}
We use $\mu_{\rm eff}$ as the mass parameter
in this subsection and restrict ourselves to real,
positive $\mu_{\rm eff}$.
Unlike in the weak-mixing analysis,
this condition also allows $m<3H/2$.

Once the quadratic mixing is resummed, the classification
in terms of a definite number of mixing insertions is no
longer literal.  The cubic interactions themselves are
unchanged from those introduced in
Eq.~\eqref{eq:interactions}.  We therefore distinguish the
three resummed bispectra by the cubic vertices proportional
to $\lambda_{\rm SE}$, $\lambda_{\rm DE}$, and
$\lambda_{\rm TE}$, namely
$\dot\phi^{\,2}\sigma$, $\dot\phi\,\sigma^2$, and
$\sigma^3$, respectively.
In the weak-mixing limit, these contributions reduce to
the SE, DE, and TE bispectra studied above.
At finite mixing, however, each contribution resums
arbitrarily many quadratic-mixing insertions through the
dressed propagators.

Our purpose here is to investigate how the full-shape
mass information found above changes once the mixing
becomes nonperturbative.
We first focus on the normalization-independent
mass-spectroscopy diagnostics
$\mathcal Q_V$ and $\mathcal Q_V^\perp$ introduced in
Eqs.~\eqref{eq:mass_precision_fixed_signal_to_noise}
and~\eqref{eq:projected_mass_precision_fixed_signal_to_noise}.
These quantities characterize the mass sensitivity at fixed
full signal-to-noise ratio and therefore allow us to isolate changes in the full-shape mass information from changes in the overall bispectrum amplitude.

For each of the three cubic vertices, we compute the
corresponding exact full shape
\begin{equation}
    S_V(k_i;\mu_{\rm eff},\lambda),
    \qquad
    V\in
    \left\{
        \dot\phi^{\,2}\sigma,\,
        \dot\phi\,\sigma^2,\,
        \sigma^3
    \right\},
    \label{eq:strong_mixing_shapes}
\end{equation}
and its mass derivative
\begin{equation}
    \left.
    \frac{\partial S_V}
         {\partial\mu_{\rm eff}}
    \right|_{\lambda},
    \label{eq:strong_mixing_mass_derivative}
\end{equation}
keeping the quadratic mixing $\lambda$ fixed.
We first consider four representative effective masses
\begin{equation}
    \mu_{\rm eff}=1,2,3,4,
\end{equation}
and vary $\lambda$ up to $1.75$.
For a fixed $\mu_{\rm eff}$, varying $\lambda$ therefore
changes the bare mass while keeping the squeezed-limit effective 
oscillation frequency fixed.
This allows us to isolate the effect of nonperturbative
mixing on the full momentum dependence of the signal.

As a consistency check, we confirmed that, for $\lambda=0.01$ and $\mu_{\rm eff}=1$, the exact strong-mixing results for $\mathcal Q_V$ and $\mathcal Q_V^\perp$ agree with their weak-mixing counterparts to within a precision of $10^{-3}$ for all three cases (SE, DE, and TE).
The same weak-mixing matching is also obtained at $\mu_{\rm eff}=2$.
Furthermore, we have checked the stability of the results under changes of the mass-derivative step and of the triangle quadrature.

\begin{figure*}[t]
    \centering
    \includegraphics[width=\textwidth]
    {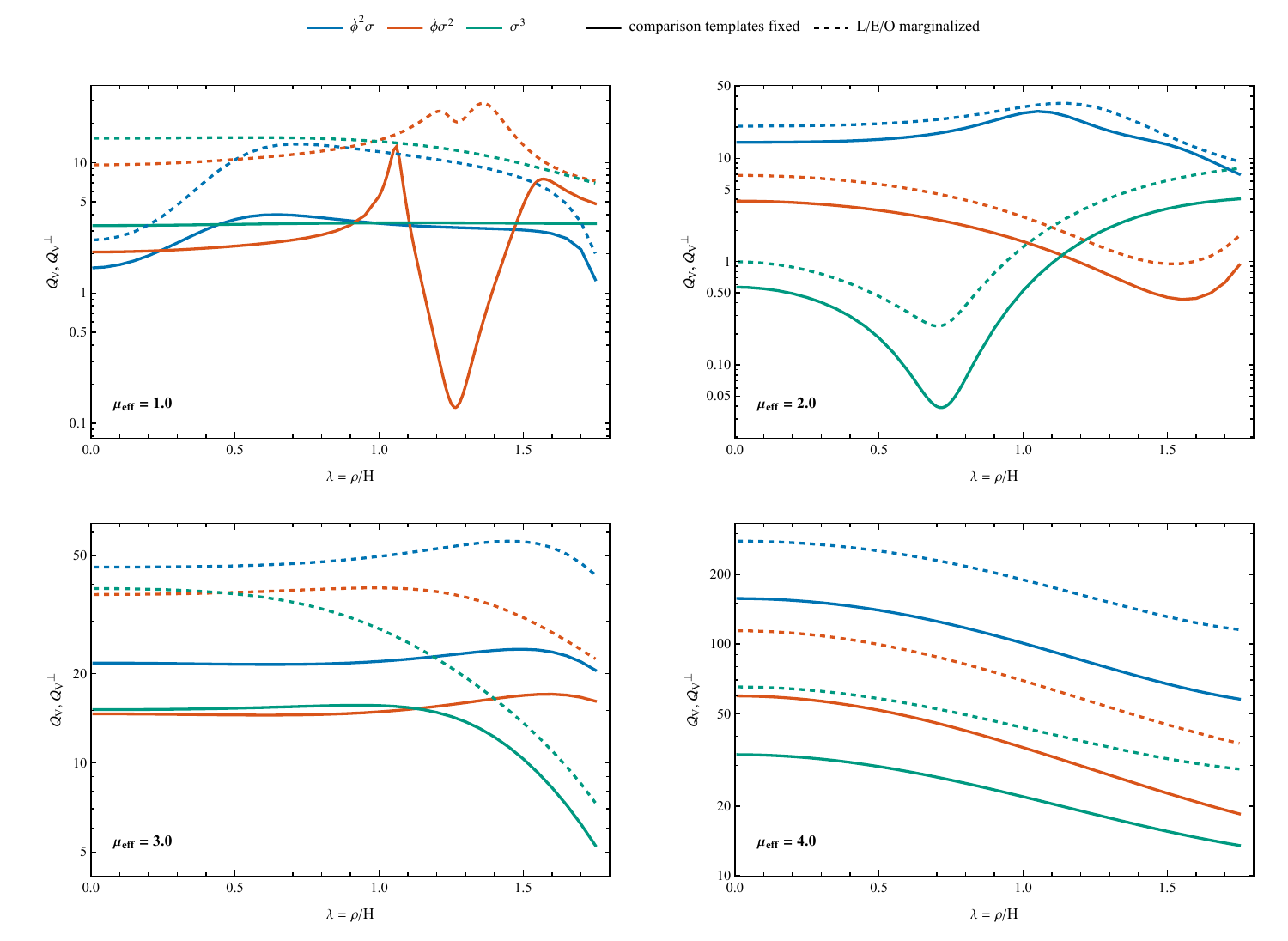}
    \caption{
Mass-spectroscopy diagnostics as functions of the
nonperturbative quadratic mixing $\lambda=\rho/H$.
The four panels correspond to
$\mu_{\rm eff}=1,2,3,4$.
The three colors represent the cubic vertices
$\dot\phi^{\,2}\sigma$, $\dot\phi\,\sigma^2$,
and $\sigma^3$, which reduce to SE, DE, and TE
in the weak-mixing limit.
Solid curves show
$\mathcal Q_V=\sigma_{\mu_{\rm eff}}(S/N)_{\rm full}$
with the comparison-template amplitudes held fixed,
while dashed curves show
$\mathcal Q_V^\perp
=\sigma_{\mu_{\rm eff}}^\perp(S/N)_{\rm full}$
after joint marginalization over the local, equilateral,
and orthogonal amplitudes.
Smaller values correspond to greater local mass
sensitivity at fixed full signal-to-noise ratio.
The weak-mixing endpoint is understood as the
$\lambda\to0$ limit.
Note that the vertical scales differ among the four panels.
}
    \label{fig:strong_mixing_Q}
\end{figure*}

Figure~\ref{fig:strong_mixing_Q} shows how
$\mathcal Q_V$ and $\mathcal Q_V^\perp$ depend on $\lambda$.
The four panels correspond to
$\mu_{\rm eff}=1,2,3,4$.
The solid curves show $\mathcal Q_V$, with the
local, equilateral, and orthogonal template amplitudes
held fixed, while the dashed curves show
$\mathcal Q_V^\perp$, after jointly marginalizing
over these comparison templates.

The dependence of the mass sensitivity on $\lambda$
can be highly nonmonotonic and differs substantially
among the three cubic vertices.
For $\mu_{\rm eff}=1$, the contribution generated by the
$\lambda_{\rm DE}$ vertex, $\dot\phi\,\sigma^2$, exhibits
particularly high mass sensitivity around
$\lambda\simeq1.2$--$1.3$ when the comparison-template
amplitudes are held fixed.
For example, at $\lambda=1.265$, we find
$\mathcal Q_V\simeq0.13$.

However, at the same parameter point, marginalizing over
the comparison templates substantially degrades the mass
sensitivity, yielding $\mathcal Q_V^\perp\simeq20.6$.
This degradation can be understood from the structure
of the Fisher matrix.
After projecting out the local, equilateral, and
orthogonal template space, the remaining mass derivative
becomes nearly aligned with the remaining amplitude
direction.
In the reduced-amplitude convention defined below,
the projected derivative alignment at this point is
$r_{f\mu_{\rm eff}}^\perp\simeq-0.998$,
so that only a very small component of the projected
mass derivative remains orthogonal to an overall
amplitude rescaling.
Consequently, the high mass sensitivity of the
unprojected full shape is largely lost after
comparison-template marginalization.

The behavior is qualitatively different at
$\mu_{\rm eff}=2$.
In this case, the $\sigma^3$ vertex exhibits
particularly high mass sensitivity around
$\lambda\simeq0.7$--$0.8$.
Importantly, both $\mathcal Q_V$ and
$\mathcal Q_V^\perp$ take small values in this region.
The high mass sensitivity therefore survives
marginalization over the standard comparison templates.

For larger effective masses, the dependence of
$\mathcal Q_V$ and $\mathcal Q_V^\perp$ on $\lambda$
becomes comparatively smooth, as illustrated by the cases
with $\mu_{\rm eff}=3$ and $4$.
The pronounced minima observed at smaller effective masses
are absent in these cases over the range of $\lambda$
considered here, although mild nonmonotonicity can remain.
Nevertheless, increasing the mixing strength can still
improve the mass sensitivity, particularly for the
$\sigma^3$ vertex.

Thus, both the cubic vertex that provides the best mass
sensitivity and the extent to which this sensitivity
survives template marginalization depend on the effective mass and the mixing strength.

\begin{figure*}[t]
    \centering
    \includegraphics[width=\textwidth]
    {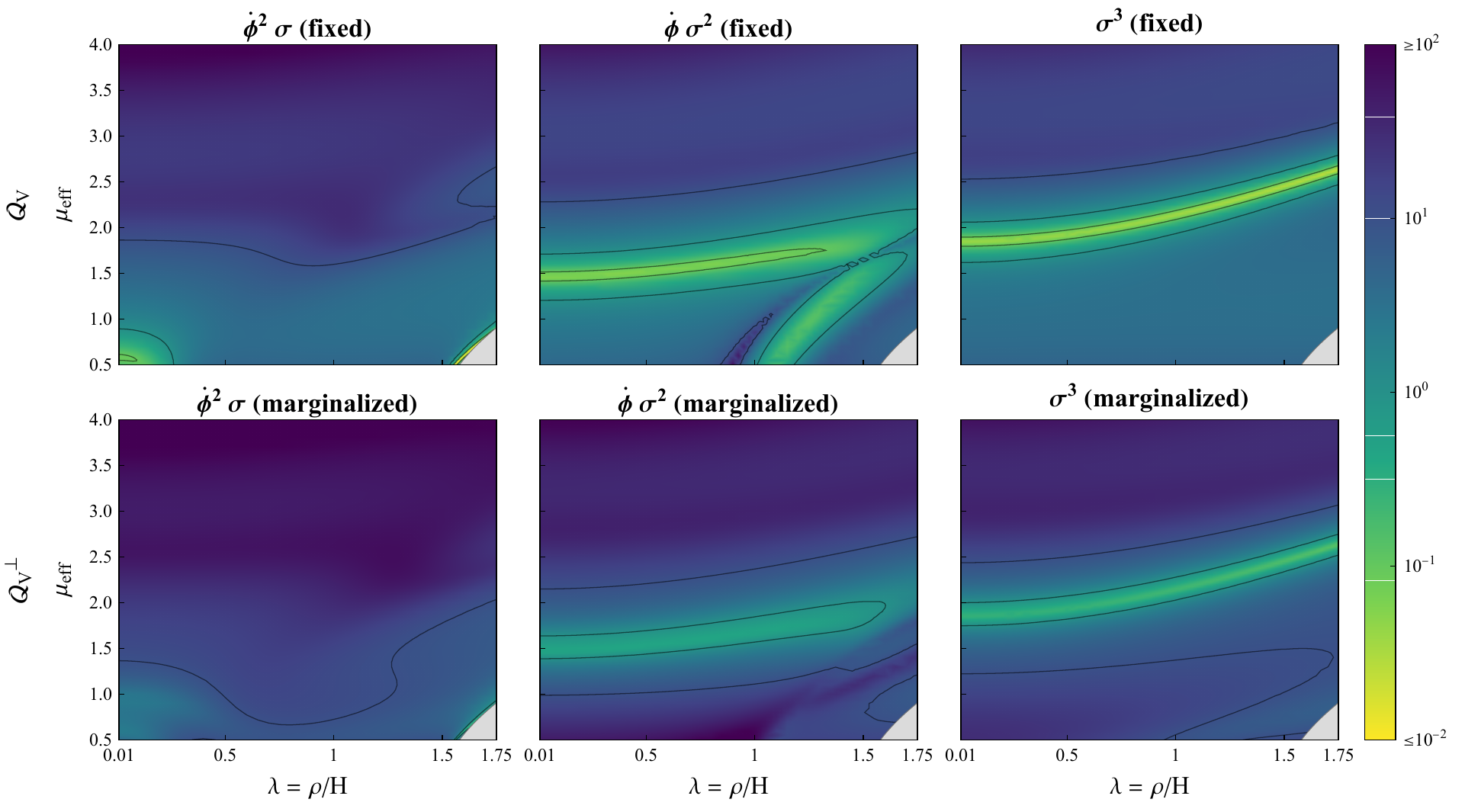}
    \caption{
    Mass-spectroscopy diagnostics in the
    $(\mu_{\rm eff},\lambda)$ plane.
    The three columns correspond to the cubic vertices
    $\dot{\phi}^2\sigma$, $\dot{\phi}\sigma^2$, and
    $\sigma^3$, respectively.
    The upper panels show $\mathcal{Q}_V$ with the
    comparison-template amplitudes held fixed,
    while the lower panels show $\mathcal{Q}_V^\perp$
    after joint marginalization over the local,
    equilateral, and orthogonal amplitudes.
    The contour lines indicate values of $0.1$, $1$,
    and $10$.
    Values outside the common color range
    $[10^{-2},10^2]$ are shown with the endpoint colors.
    The gray regions are excluded by the requirement
    of positive bare mass squared.
    The mass derivatives are evaluated at fixed $\lambda$.
    }
    \label{fig:strong_mixing_2d}
\end{figure*}

To explore these features over a wider parameter range,
we extend our analysis to the two-dimensional parameter
space $(\mu_{\rm eff},\lambda)$.
Figure~\ref{fig:strong_mixing_2d} shows
$\mathcal{Q}_V$ and $\mathcal{Q}_V^\perp$
for $0.5\leq\mu_{\rm eff}\leq4$ and
$0.01\leq\lambda\leq1.75$, restricting the analysis
to positive bare mass squared.

The regions of high mass sensitivity form characteristic
bands in the parameter space.
For the $\dot{\phi}\sigma^2$ vertex, the mass sensitivity
in some of these regions is substantially degraded
after comparison-template marginalization.
By contrast, for the $\sigma^3$ vertex, the band of
high mass sensitivity extends toward larger
$\mu_{\rm eff}$ as the mixing increases and remains
clearly visible after marginalization.
The extended mass range also reveals a narrow region
of high mass sensitivity for the $\dot{\phi}^2\sigma$
vertex near the boundary of small bare mass squared.

These results show that strong mixing does more than
modify the overall amplitude of a cosmological-collider
signal.
It can reorganize the full momentum dependence and the
orientation of the amplitude and mass directions
in bispectrum space.
Consequently, the efficiency of particle-mass
spectroscopy can vary strongly and nonmonotonically with
$\lambda$, even when the effective mass parameter
$\mu_{\rm eff}$ is held fixed.

The diagnostics above are insensitive to an overall
normalization of the bispectrum and therefore isolate the
efficiency of mass spectroscopy from the absolute signal
amplitude.
It is nevertheless useful to illustrate how the absolute
signal-to-noise ratio and mass uncertainty behave once a
definite amplitude convention is specified.
For this purpose, we adopt a weak-limit-matched reduced
normalization 
as follows.
Let $R(\mu_{\rm eff},\lambda)$ denote the exact
strong-mixing enhancement factor for the curvature power
spectrum~\cite{Huenupi:2026abj}, defined by
\begin{equation}
    P_\zeta(k;\mu_{\rm eff},\lambda)
    =
    R(\mu_{\rm eff},\lambda)\,
    P_\zeta^{(0)}(k),
    \label{eq:strong_mixing_R}
\end{equation}
where $P_\zeta^{(0)}$ denotes the corresponding
unmixed normalization.
When the bispectrum is expressed in terms of the observed
scalar amplitude $A_s$, the corresponding dressed shape
acquires the factor $R^{-3/2}$ due to this enhancement.
We then define the reduced shapes
\begin{equation}
    \overline S_V(k_i;\mu_{\rm eff},\lambda)
    \equiv
    \lambda^{-n_V}
    R(\mu_{\rm eff},\lambda)^{-3/2}
    S_V(k_i;\mu_{\rm eff},\lambda),
    \label{eq:strong_mixing_reduced_shape}
\end{equation}
where
\begin{equation}
    n_V=
    \begin{cases}
        1, & V=\dot\phi^{\,2}\sigma,\\
        2, & V=\dot\phi\,\sigma^2,\\
        3, & V=\sigma^3.
    \end{cases}
    \label{eq:strong_mixing_reduced_power}
\end{equation}
The factors $\lambda^{-n_V}$ remove the leading
weak-mixing scaling associated with the number of
quadratic-mixing insertions in the corresponding SE, DE,
and TE limits.

We fix the remaining normalization by matching it to the
weak-mixing limit at $\mu_{\rm eff}=1$,
\begin{equation}
    \overline s_V^{\,\rm ref}
    \equiv
    \lim_{\lambda\to0}
    \overline S_V(k,k,k;\mu_{\rm eff}=1,\lambda),
    \label{eq:strong_mixing_reduced_reference}
\end{equation}
and define
\begin{equation}
    B_\zeta^{V}
    =
    \frac{A_\zeta^2}{(k_1k_2k_3)^2}
    \frac{6 f_{\rm NL}^{V,\rm red}}
         {\overline s_V^{\,\rm ref}}
    \overline S_V(k_i;\mu_{\rm eff},\lambda).
    \label{eq:strong_mixing_reduced_bispectrum}
\end{equation}
Numerically, we implement the weak-mixing reference using
$\lambda=0.01$, for which the weak-mixing results are
already reproduced at the $10^{-3}$ level or better.
In the following figure,  we set $f_{\rm NL}^{V,\rm red}=1$.

\begin{figure*}[t]
    \centering
    \includegraphics[width=\textwidth]
    {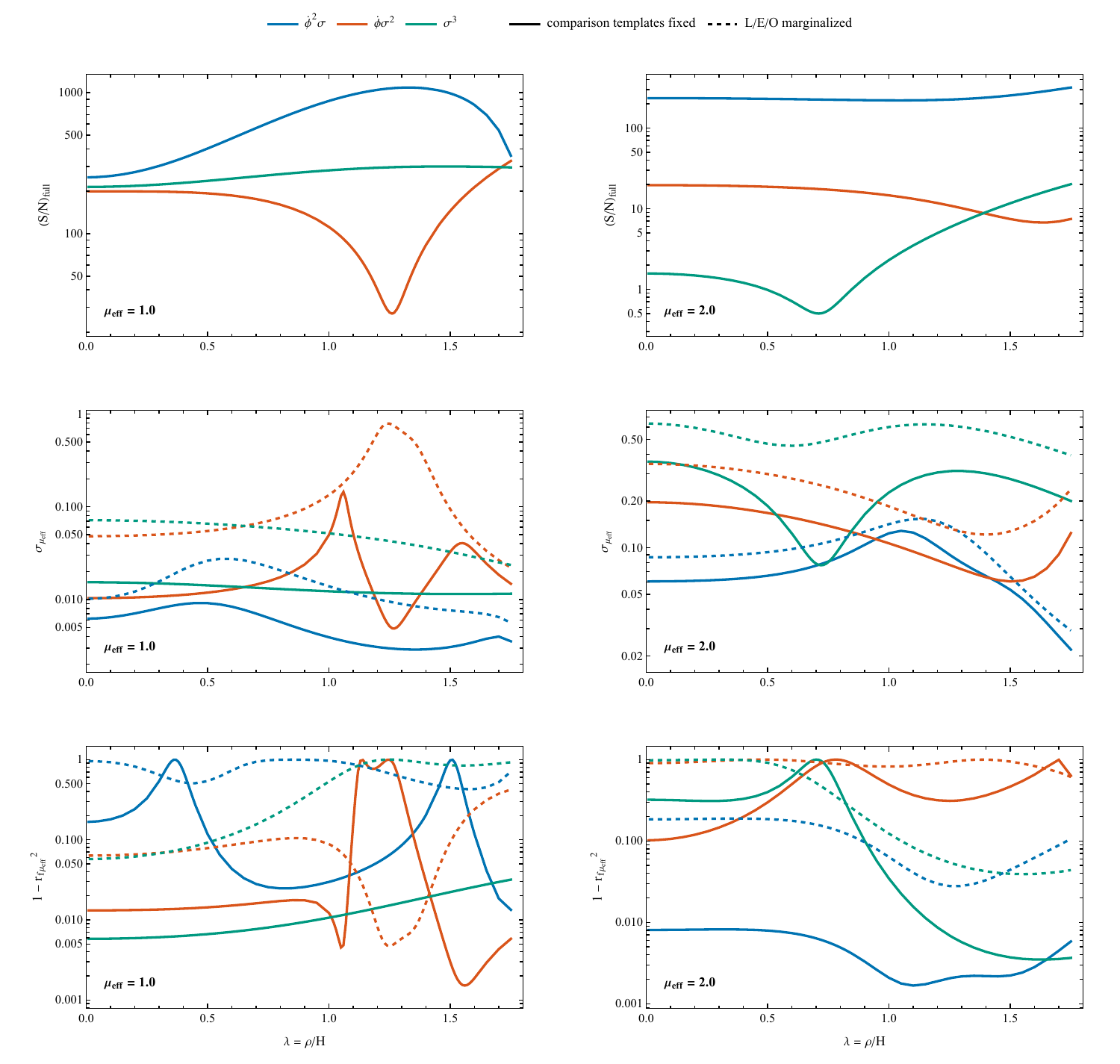}
    \caption{
    Absolute strong-mixing diagnostics using the
    weak-limit-matched reduced-amplitude convention of
    Eqs.~\eqref{eq:strong_mixing_reduced_shape}--\eqref{eq:strong_mixing_reduced_bispectrum},
    with $f_{\rm NL}^{V,\rm red}=1$.
    The left and right columns correspond to
    $\mu_{\rm eff}=1$ and $2$, respectively.
    From top to bottom, the rows show the full
    signal-to-noise ratio $(S/N)_{\rm full}$,
    the mass uncertainty $\sigma_{\mu_{\rm eff}}$,
    and the derivative-alignment diagnostic
    $1-r_{f\mu_{\rm eff}}^2$.
    In the middle and lower rows, solid curves hold the
    local, equilateral, and orthogonal template amplitudes
    fixed, while dashed curves show the corresponding
    quantities after joint marginalization over these
    templates.
    The three colors denote the cubic vertices
    $\dot\phi^{\,2}\sigma$,
    $\dot\phi\,\sigma^2$, and $\sigma^3$.
    }
    \label{fig:strong_mixing_absolute}
\end{figure*}

For illustration, we focus on the two cases with
$\mu_{\rm eff}=1$ and $2$ for the absolute diagnostics.
Figure~\ref{fig:strong_mixing_absolute} shows the results, with the left and
right columns corresponding to $\mu_{\rm eff}=1$
and $2$, respectively.
The top row shows the full signal-to-noise ratio,
the middle row the mass uncertainty, and the bottom row
the amplitude--mass alignment.
For the latter two diagnostics, solid curves correspond
to fixed comparison-template amplitudes and dashed curves
to joint marginalization over the local, equilateral, and
orthogonal templates.

The absolute diagnostics make 
several features in Fig.~\ref{fig:strong_mixing_Q} originating from the Fisher matrix structure more explicit.
For example, for $\mu_{\rm eff}=1$ and the
$\dot\phi\,\sigma^2$ vertex near $\lambda=1.265$, the
unprojected mass uncertainty becomes very small,
$\sigma_{\mu_{\rm eff}}\simeq4.9\times10^{-3}$,
whereas after comparison-template marginalization it
increases to
$\sigma_{\mu_{\rm eff}}^\perp\simeq0.76$.
At the same point,
$1-r_{f\mu_{\rm eff}}^2\simeq0.90$, while the projected
quantity is only
$1-(r_{f\mu_{\rm eff}}^\perp)^2\simeq4.9\times10^{-3}$.
This directly confirms that the degradation of
$\mathcal Q_V^\perp$ is driven by the near-alignment of the
projected amplitude and mass directions rather than by a
loss of mass dependence in the unprojected full shape.

For $\mu_{\rm eff}=2$, the $\sigma^3$ contribution near
$\lambda\simeq0.7$--$0.8$ provides a contrasting example.
The mass sensitivity is enhanced already before
marginalization and remains comparatively strong after the
comparison templates are projected out, consistent with
the simultaneous minima of $\mathcal Q_V$ and
$\mathcal Q_V^\perp$ seen in
Fig.~\ref{fig:strong_mixing_Q}.

We emphasize that the absolute quantities in
Fig.~\ref{fig:strong_mixing_absolute} depend on the
amplitude convention adopted above.
The reduced normalization is designed to factor out the
leading weak-mixing powers
$\lambda^{n_V}$ and to match continuously onto the
weak-mixing SE, DE, and TE conventions.
It should therefore be regarded as a phenomenological
diagnostic of the additional modification produced by
nonperturbative mixing, rather than as a forecast at fixed
microscopic cubic couplings.
By contrast, the quantities
$\mathcal Q_V$, $\mathcal Q_V^\perp$ are invariant under an overall rescaling of the
bispectrum and do not depend on this convention.

A fully model-dependent prediction for the absolute detection
significance at fixed microscopic couplings would instead require
specifying the cubic coefficients and the quadratic mixing within
a concrete model.

\subsection{Impact of secondary non-Gaussianity}
\label{sec:secondary_ng}

In the preceding analysis, we have focused on the
information carried by primordial bispectra, without
including secondary non-Gaussianity.
Even in the Dark Ages, secondary non-Gaussianity arises
from the nonlinear evolution of density and velocity
perturbations and the nonlinear response of the
$21\,\mathrm{cm}$ brightness temperature.
To assess the impact of this effect on our forecasts,
we revisit the weak-mixing case and investigate how
uncertainties in the secondary bispectrum affect the
constraints on the exchange amplitude and mass parameter.

We adopt the secondary bispectrum of
Ref.~\cite{Floss:2022grj}, together with their publicly
available brightness-temperature coefficients and baryon
transfer functions.
Assuming that the fiducial secondary bispectrum can be
modeled and subtracted, we parametrize its residual as
\begin{equation}
    \Delta B_{\rm sec}
    =
    \sum_{a=1}^{4}
    \Delta q_a
    \left.
    \frac{\partial B_{\rm sec}}{\partial q_a}
    \right|_{\rm fid},
    \label{eq:secondary_residual}
\end{equation}
where
$q_a\in\{\alpha_{1,1},\alpha_{2,1},
\alpha_{2,2},\overline{T}_{21}\}$
are the coefficients entering the brightness-temperature
expansion in Ref.~\cite{Floss:2022grj}.
We treat the four additive offsets $\Delta q_a$ as
independent nuisance parameters shared across redshift,
without imposing external priors. In this analysis, we vary these parameters only in
the secondary bispectrum, keeping the linear transfer
functions and the Gaussian covariance fixed.
Since the fiducial secondary bispectrum is independent
of the exchange amplitude and mass parameter, the
forecasts with the secondary bispectrum fixed coincide
with those without the secondary bispectrum under
the fixed Gaussian covariance approximation.

\begin{figure*}[t]
    \centering
    \includegraphics[width=\textwidth]
    {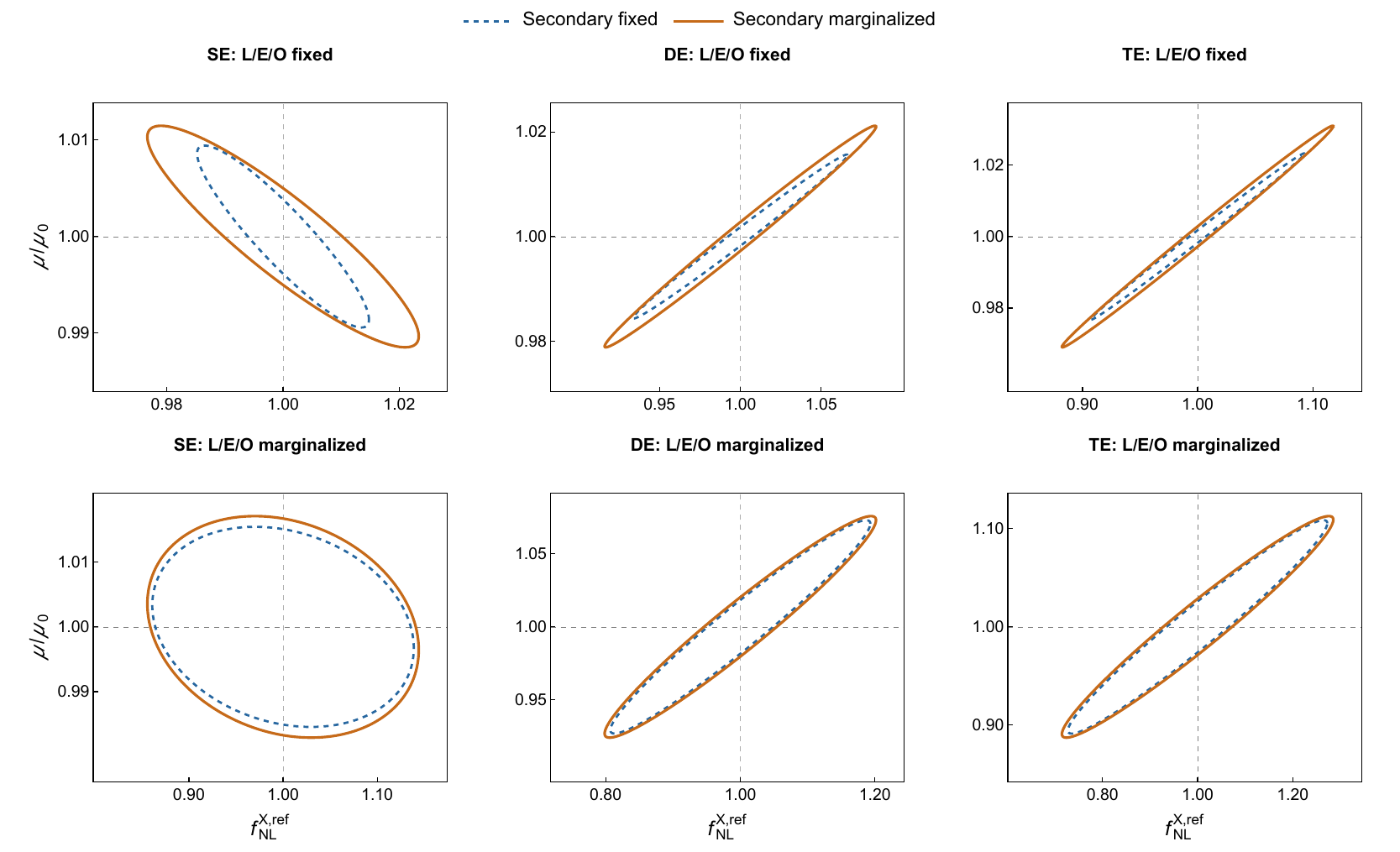}
    \caption{
    Joint $68\%$ confidence contours for the exchange
    amplitude and mass parameter at $\mu_0=1$.
    The upper and lower panels correspond to forecasts
    with the local, equilateral, and orthogonal template
    amplitudes fixed and marginalized, respectively.
    Dashed and solid curves show the results with
    the secondary residual parameters fixed and
    marginalized, respectively.
    }
    \label{fig:secondary_contours}
\end{figure*}

Figure~\ref{fig:secondary_contours} shows the impact of
marginalizing over the secondary residual parameters on
the joint amplitude--mass constraints at $\mu_0=1$.
When the local, equilateral, and orthogonal template
amplitudes are held fixed (upper panels), 
the marginalization of the secondary bispectrum
leads to a noticeable degradation of
the constraints.
However, its additional impact becomes considerably
smaller when these primordial template amplitudes
are also marginalized (lower panels).

\begin{figure*}[t]
    \centering
    \includegraphics[width=\textwidth]
    {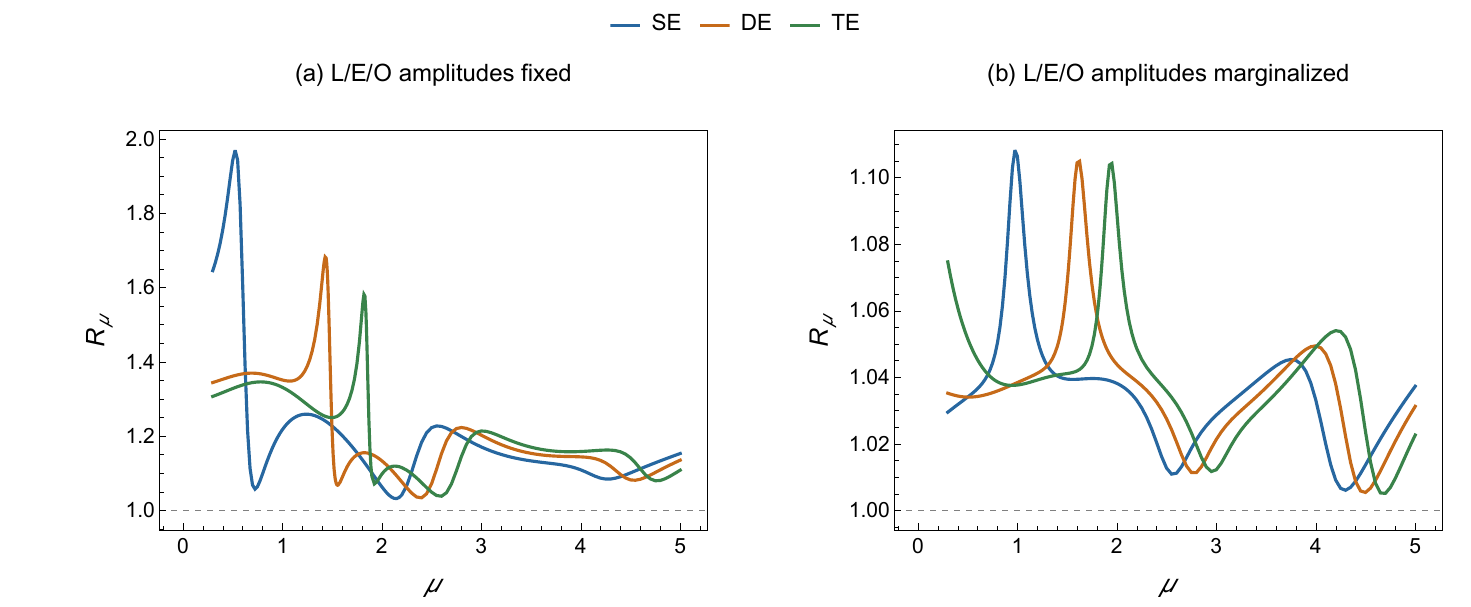}
    \caption{
    Ratio of the marginalized mass uncertainties
    with and without marginalization over the
    secondary residual parameters.
    The local, equilateral, and orthogonal template
    amplitudes are held fixed (left panel) or
    marginalized (right panel).
    The horizontal line indicates no additional
    degradation.
    Note the different vertical scales of the two
    panels.
    }
    \label{fig:secondary_mass_ratios}
\end{figure*}

To examine the mass dependence of this effect,
we define the ratio
\begin{equation}
    R_\mu(\mu)
    \equiv
    \frac{\sigma_\mu^{\rm sec,marg}(\mu)}
         {\sigma_\mu^{\rm sec,fix}(\mu)},
    \label{eq:secondary_mass_ratio}
\end{equation}
where the superscripts denote the cases with the
secondary residual parameters marginalized and fixed,
respectively.
Figure~\ref{fig:secondary_mass_ratios} shows $R_\mu$
as a function of $\mu$, with the primordial
comparison-template amplitudes (L/E/O) fixed (left panel)
and marginalized (right panel).
When the primordial comparison-template amplitudes 
are held fixed, the impact of secondary marginalization
depends on the mass and exchange topology, and the
mass uncertainty can increase by a factor of nearly
two 
only
in some mass ranges.
Once these amplitudes are marginalized, however, the
additional increase is at most approximately $11\%$
for all three exchange topologies over the sampled
mass range $0.3\leq\mu\leq5$.

\begin{figure*}[t]
    \centering
    \includegraphics[width=\textwidth]
    {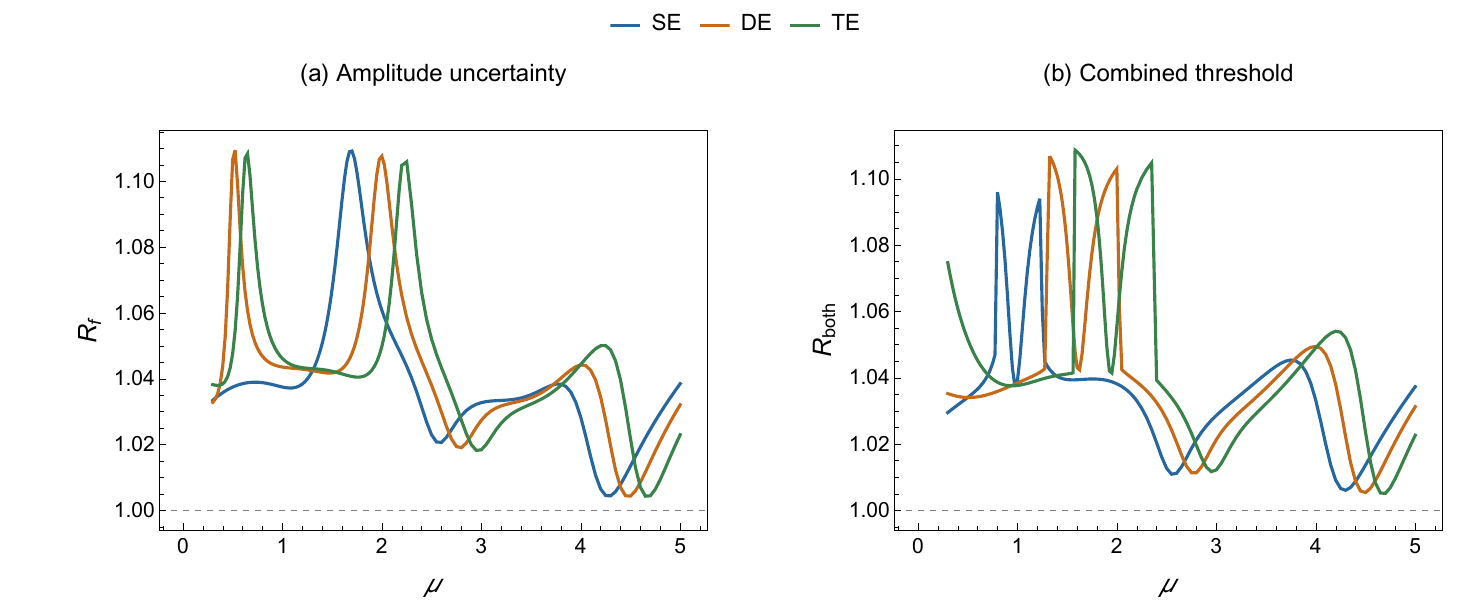}
    \caption{
    Ratios of the marginalized amplitude uncertainty
    $\sigma_f$ (left panel) and the required reference
    amplitude $f_{\rm both}^{X}$ (right panel) with and
    without marginalization over the secondary residual
    parameters.
    Both the numerator and denominator of each ratio
    are evaluated after marginalizing over the local,
    equilateral, and orthogonal template amplitudes.
    }
    \label{fig:secondary_LEO_ratios}
\end{figure*}

Similarly, we define
\begin{equation}
    R_f(\mu)
    \equiv
    \frac{\sigma_f^{\rm sec,marg}(\mu)}
         {\sigma_f^{\rm sec,fix}(\mu)},
    \quad
    R_{\rm both}(\mu)
    \equiv
    \frac{f_{\rm both}^{X,\rm sec,marg}(\mu)}
         {f_{\rm both}^{X,\rm sec,fix}(\mu)}.
    \label{eq:secondary_amplitude_ratios}
\end{equation}
Here, $R_f$ quantifies the degradation in the
amplitude $f$ measurement, while $R_{\rm both}$ quantifies
the increase in the reference amplitude $f_{\text {both }}^X$ required for
both signal detection and a ten-percent mass measurement (see Eq.~\eqref{eq:combined_amplitude_threshold}).
Figure~\ref{fig:secondary_LEO_ratios} shows these
ratios after marginalizing over the primordial
comparison-template amplitudes.
Both ratios remain below approximately $1.11$
over the sampled mass range.
Thus, although the impact of secondary marginalization
depends on the mass and exchange topology, the main
features of our weak-mixing forecasts with
comparison-template marginalization are robust against
the secondary bispectrum uncertainties considered here. We emphasize that the analysis in this subsection
includes the secondary bispectrum while retaining
the Gaussian covariance.

\subsection{Dependence on the maximum baseline}
\label{sec:baseline_dependence}

Our fiducial forecasts adopt a maximum baseline of
$b_{\max}=100\,\mathrm{km}$.
Since non-Gaussian contributions to the bispectrum
covariance may become important on small scales
and degrade constraints on $f_{\rm NL}$
\cite{Floss:2022NGCov},
it is useful to examine how our forecasts change
when such scales are excluded.

To this end, we repeat the weak-mixing forecasts
without secondary marginalization for shorter
maximum baselines of $b_{\max}=50$ and
$20\,\mathrm{km}$, while keeping all other survey
parameters unchanged.
For $b_{\max}=20\,\mathrm{km}$, the redshift-dependent
cutoff $K_b(z)$ remains below $2\,\mathrm{Mpc}^{-1}$
throughout the redshift range considered here.

For scale-invariant primordial bispectra, if the
effect of the finite lower cutoff $k_{\min}$ is
negligible, the Fisher matrix scales as
\begin{equation}
    F_{ij}\propto b_{\max}^3.
\end{equation}
The parameter uncertainties therefore scale as
$b_{\max}^{-3/2}$.
Reducing the maximum baseline from $100\,\mathrm{km}$
to $50$ and $20\,\mathrm{km}$ is thus expected to
increase the uncertainties by factors of
$\sqrt{8}$ and $\sqrt{125}$, respectively,
without changing the geometry of the Fisher ellipses.

\begin{figure*}[t]
    \centering
    \includegraphics[width=\textwidth]
    {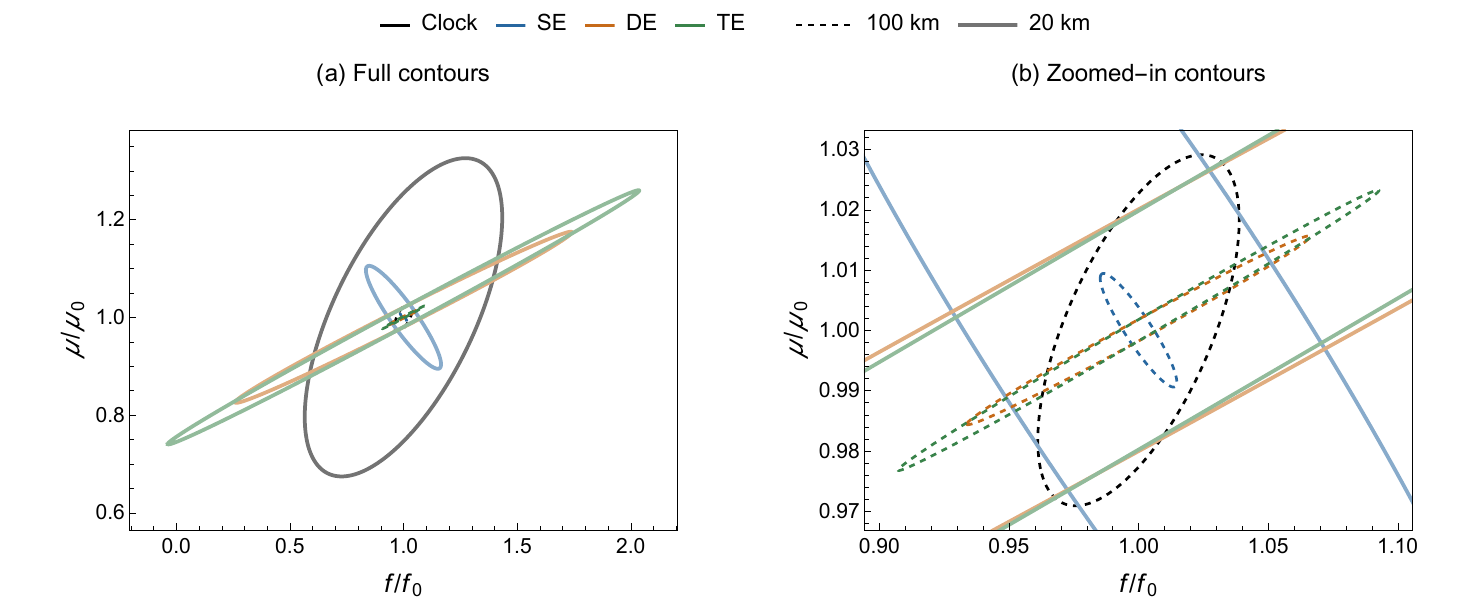}
    \caption{
    Joint $68\%$ amplitude--mass Fisher contours
    at $\mu_0=1$ for the squeezed-clock template
    and the full SE, DE, and TE bispectra.
    Dashed and solid curves correspond to maximum
    baselines of $100$ and $20\,\mathrm{km}$,
    respectively.
    The comparison-template amplitudes are held fixed.
    The right panel shows a zoomed-in view of
the region around the $100\,\mathrm{km}$ contours.
    }
    \label{fig:baseline_contours}
\end{figure*}

Figure~\ref{fig:baseline_contours} compares the
Fisher ellipses obtained with maximum baselines
of $100$ and $20\,\mathrm{km}$.
We have also checked that the contours almost perfectly
overlap after removing the expected mode-counting factor.
We find similarly good agreement for a maximum
baseline of $50\,\mathrm{km}$.
Thus, when the comparison-template amplitudes are
held fixed, reducing the maximum baseline primarily
changes the overall uncertainties rather than
the amplitude--mass degeneracy.

To examine the baseline dependence over a wider
mass range, we define
\begin{equation}
    D_\mu(b_{\max};\mu)
    \equiv
    \frac{\sigma_\mu(b_{\max};\mu)}
    {a_b\,\sigma_\mu(100\,\mathrm{km};\mu)},
    \label{eq:baseline_mass_ratio}
\end{equation}
where
\begin{equation}
    a_b\equiv
    \left(
        \frac{100\,\mathrm{km}}{b_{\max}}
    \right)^{3/2}.
\end{equation}
The deviation of $D_\mu$ from unity quantifies
the change in the mass uncertainty beyond the
expected mode-counting scaling.

\begin{figure*}[t]
    \centering
    \includegraphics[width=\textwidth]
    {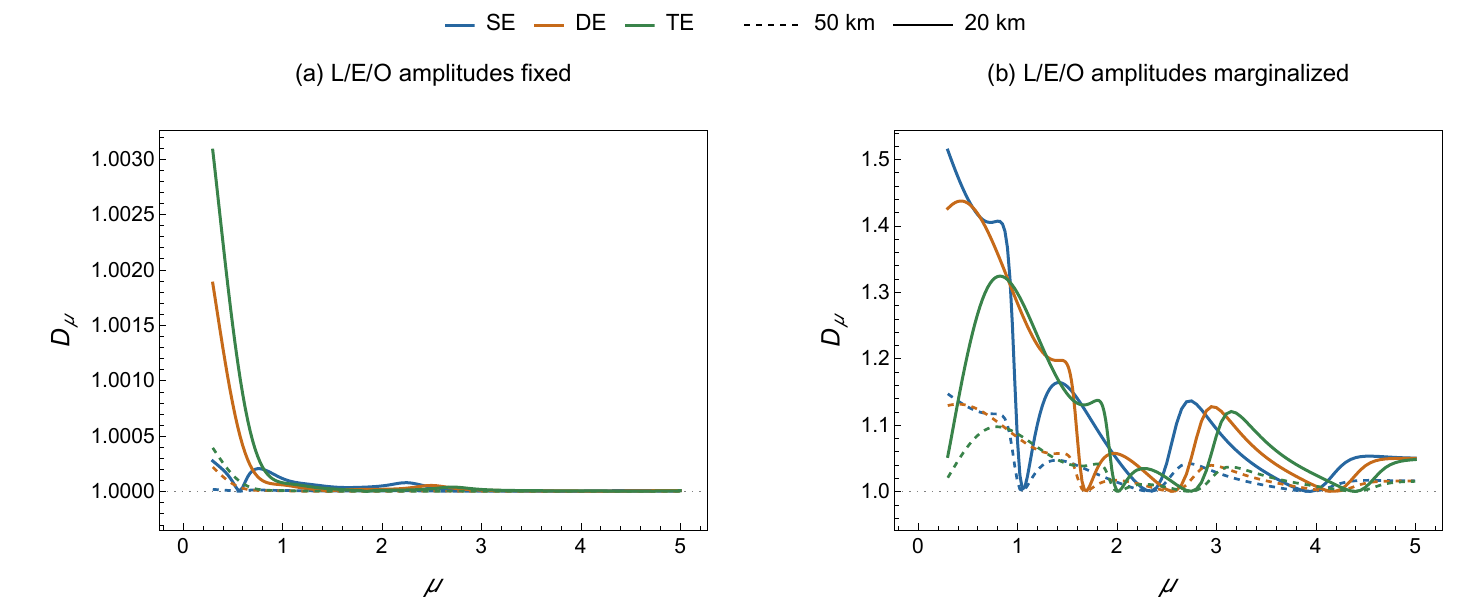}
    \caption{
    Ratio $D_\mu$ defined in
    Eq.~\eqref{eq:baseline_mass_ratio}
    for maximum baselines of $50\,\mathrm{km}$
    (dashed) and $20\,\mathrm{km}$ (solid).
    The local, equilateral, and orthogonal template
    amplitudes are held fixed (left panel) or
    marginalized (right panel).
    Note the different vertical scales
    of the two panels.
    }
    \label{fig:baseline_mass_scaling}
\end{figure*}

As shown in Fig.~\ref{fig:baseline_mass_scaling},
when the comparison-template amplitudes are held
fixed, the deviation from unity is less than
$0.4\%$ for all three exchange topologies over
the sampled mass range $0.3\leq\mu\leq5$.
After marginalizing over the comparison-template
amplitudes, however, additional deviations appear.
For $b_{\max}=20\,\mathrm{km}$, the mass uncertainties
increase beyond the expected mode-counting scaling
by up to approximately $51\%$, $44\%$, and $32\%$
for SE, DE, and TE, respectively.

This behavior can be understood from the finite
lower cutoff $k_{\min}$.
Reducing the maximum baseline increases the minimum
accessible momentum ratio $k_{\min}/K_b(z)$,
thereby excluding more squeezed configurations.
This particularly affects the local template,
whose norm is sensitive to the squeezed region,
and consequently changes the projection onto
the comparison-template space.

\begin{figure*}[t]
    \centering
    \includegraphics[width=\textwidth]
    {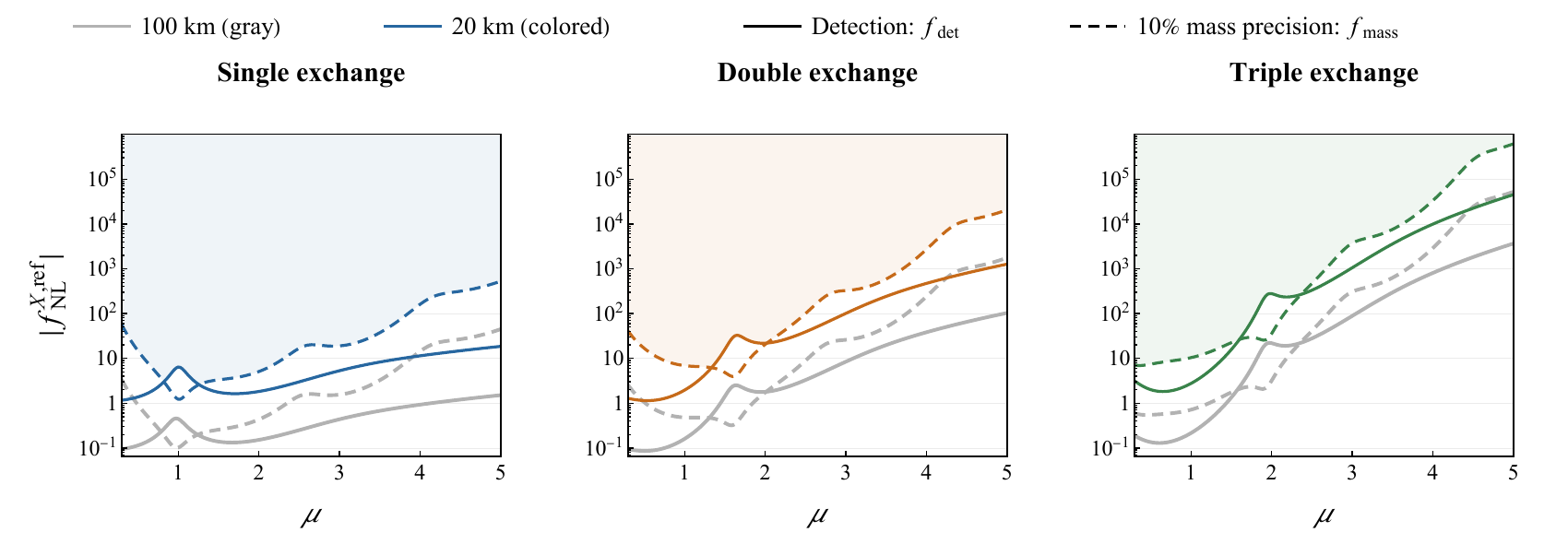}
    \caption{
    Reference-amplitude magnitudes required for detection
    and mass measurement, as in
Fig.~\ref{fig:required_amplitudes}, for maximum
    baselines of $100\,\mathrm{km}$ (gray curves) and
    $20\,\mathrm{km}$ (colored curves).
    Solid curves give the threshold for $(S/N)_\perp\geq 5$,
    while dashed curves give the threshold for a ten-percent
    local measurement of $\mu$.
    The shaded regions satisfy both requirements for
    $b_{\max}=20\,\mathrm{km}$.
    The local, equilateral, and orthogonal template amplitudes
    are marginalized jointly without external priors.
    }
    \label{fig:baseline_required_amplitudes}
\end{figure*}

We find similar cutoff dependence for the
fixed-signal-to-noise mass diagnostics
$\mathcal{Q}_X$ and $\mathcal{Q}_X^\perp$.
Figure~\ref{fig:baseline_required_amplitudes}
compares the reference amplitudes required for
detection and mass measurement for maximum baselines
of $100$ and $20\,\mathrm{km}$.
Although some deviations from the simple mode-counting
scaling appear after comparison-template marginalization,
the overall mass dependence of the required amplitudes
is largely preserved.
For example, at $\mu=1$ and
$b_{\max}=20\,\mathrm{km}$, the required amplitudes
$f_{\rm both}^{X}$ are approximately
$6.4$, $6.9$, and $10.4$ for SE, DE, and TE,
respectively.
As in the $100\,\mathrm{km}$ case, the detection
requirement is more restrictive for SE, whereas
the mass-precision requirement is more restrictive
for DE and TE.

We emphasize that this analysis examines the
cutoff dependence of our forecasts within the
Gaussian covariance approximation, rather than
directly accounting for non-Gaussian covariance.
Nevertheless, we find that excluding small scales to mitigate non-Gaussian covariance degrades the overall sensitivity but leaves the qualitative trends of our forecasts unchanged.

As a final remark, we comment on a possible way to reduce the impact of non-Gaussian covariance. 
If the linear density field can be reconstructed before estimating the bispectrum, the loss of information due to non-Gaussian covariance could be mitigated. This procedure is referred to as ``degravitating" the data in \cite{Floss:2022NGCov}. This approach is analogous to CMB delensing, and has been shown to improve constraints on $f_{\rm NL}$ from the galaxy bispectrum \cite{Shirasaki:2020vkk}. Since the 21\,cm signal from the Dark Ages is free of astrophysical uncertainties and remains in the perturbative regime down to small scales, it is a particularly suitable target for such a technique. Therefore the Gaussian-covariance forecasts presented in this paper may be regarded as the limit achievable with such an ideal reconstruction.

\section{Conclusions}
\label{sec:conclusions}

We have investigated the prospects for probing scalar
cosmological-collider signals with Dark-Ages 21\,cm observations
using the full momentum dependence of the primordial bispectrum.
Focusing first on the weak-mixing regime, we considered the
single-, double-, and triple-exchange contributions generated by
the three cubic interactions introduced in Sec.~\ref{sec:model}.
Unlike squeezed-limit clock templates, the full exchange
bispectra retain both oscillatory and non-oscillatory information
over the entire physical triangle domain.

A first important result is that the full exchange shapes can
differ substantially from the commonly used squeezed-limit clock
template when compared over the complete momentum domain.
At $\mu=1$, the full-domain cosines with the clock template are
only about $0.08$--$0.26$, even though much larger overlaps are
recovered once the comparison is restricted to sufficiently
squeezed configurations. At the same time, the three exchange
shapes are highly correlated with one another and have large
overlaps with the equilateral template. These results emphasize
that agreement in the squeezed limit does not by itself imply
agreement of the full bispectrum shape, and motivate the use of
the complete momentum dependence in parameter forecasts.

Using a cosmic-variance-limited Dark-Ages survey with
a $100\,{\rm km}$ baseline, we performed joint forecasts
for the exchange amplitude and mass parameter. For the reference
amplitude $f_{\rm NL}^{X,\rm ref}=1$ and $\mu=1$, and with the
comparison-template amplitudes held fixed, the marginalized
fractional mass uncertainties are approximately $0.62\%$,
$1.03\%$, and $1.53\%$ for single, double, and triple exchange,
respectively. We further found that the mass sensitivity is
strongly nonmonotonic and depends on the exchange topology.
In particular, the topology that provides the most precise mass
measurement at fixed signal-to-noise ratio changes as the
fiducial mass is varied. This shows that the detectability of a
bispectrum and its usefulness for particle-mass spectroscopy are
distinct properties of the signal.

We also examined the impact of marginalizing over the local,
equilateral, and orthogonal comparison templates.
At $\mu=1$, the marginalized fractional mass uncertainties
increase to approximately $1.02\%$, $4.81\%$, and $7.16\%$
for single, double, and triple exchange, respectively.
Interestingly, template marginalization leads to the largest
relative degradation of the amplitude constraint for SE,
but the smallest relative degradation of its mass constraint.
We further introduced separate thresholds for signal detection
and for a ten-percent local measurement of the mass parameter.
At $\mu=1$, satisfying both requirements demands reference
amplitudes of approximately $0.447$, $0.481$, and $0.716$ for
single, double, and triple exchange, respectively.

As an extension beyond the perturbative-mixing regime,
we also studied the full-shape mass information when
the quadratic mixing is treated nonperturbatively.
The resulting dependence on the mixing strength
can be highly nonmonotonic and differs among the three
cubic vertices.
In some regions of parameter space, strong mixing
can substantially enhance the mass information
carried by the unprojected full shape, while in others
this improvement is largely removed after marginalization
over the standard comparison templates.
In particular, for the $\sigma^3$ vertex, the
two-dimensional scan reveals a band of high mass
sensitivity that persists after marginalization
over the comparison templates.
For larger effective masses, we find a comparatively
smooth dependence on the mixing strength over the
parameter range considered here.
These results show that strong mixing can reorganize
not only the overall amplitude but also the momentum
dependence and the amplitude--mass geometry of the
bispectrum.

We also investigated the impact of uncertainties
in the secondary bispectrum on our weak-mixing forecasts.
We found that the impact of marginalizing over the secondary residual parameters on the constraint is relatively small
once the local, equilateral,
and orthogonal template amplitudes are marginalized.
In this case, the mass uncertainty increases by at most
approximately $11\%$ over the sampled mass range for
all three exchange topologies.

We further examined the dependence of our weak-mixing
forecasts on the maximum interferometer baseline.
When the comparison-template amplitudes are held fixed,
the parameter uncertainties closely follow the expected
mode-counting scaling, $b_{\max}^{-3/2}$.
After marginalizing over these templates, additional
deviations arise due to the reduced range of accessible
squeezed configurations.
Nevertheless, the overall mass dependence of the
forecasts is largely preserved when the maximum baseline
is reduced from $100\,\mathrm{km}$ to $20\,\mathrm{km}$.

The present analysis is designed to isolate the information
carried by the primordial full exchange shapes.
For the 21\,cm forecasts, we adopt a cosmic-variance-limited
benchmark with Gaussian covariance, neglecting instrumental
noise and foreground effects, while the angular resolution
is modeled through an isotropic momentum cutoff.
Although we have investigated the impact of uncertainties
in the secondary bispectrum, we have not included
non-Gaussian contributions to the bispectrum covariance.
The absolute strong-mixing forecasts additionally depend
on the amplitude convention: our weak-limit-matched
reduced normalization is intended to characterize the
modifications induced by nonperturbative mixing, rather
than to represent a prediction at fixed microscopic
cubic couplings.
A more model- and experiment-specific analysis should
incorporate the microscopic cubic couplings, together
with a realistic treatment of instrumental noise,
foreground effects, and non-Gaussian covariance.
The present results nevertheless demonstrate that
the full momentum dependence of cosmological-collider
bispectra can carry substantial information beyond
the squeezed limit, and that Dark-Ages 21\,cm tomography
provides a promising arena for exploiting this information
for particle-mass spectroscopy.

\vskip 4pt
\noindent\textbf{Acknowledgements.---}
S.A. is supported by the Japan Science and Technology Agency (JST) 
as part of Adopting Sustainable Partnerships for Innovative Research Ecosystem (ASPIRE), 
grant JPMJAP2318, and by JSPS KAKENHI Grant Number 26K07078.
T.T. is  supported in part by the JSPS KAKENHI Grant Number JP25K01004 and MEXT KAKENHI Grant Numbers JP25H01543 and JP26H00402. The authors acknowledge the use of ChatGPT (OpenAI)
for assistance in checking analytical derivations,
developing and checking numerical implementations,
identifying possible inconsistencies, and improving
the presentation of the manuscript.
All AI-assisted outputs were independently verified
by the authors, who take full responsibility for
the content of the manuscript.

\appendix

\section{Full-shape representations}
\label{app:shapes}

\subsection{Single-exchange kernel}
\label{app:SE_kernel}

Here we give the explicit kernel entering
Eq.~\eqref{eq:SE_full_shape}.
To make contact with the notation of Ref.~\cite{Qin:2023ejc},
we denote 
the Hankel seed integral introduced there
by $\widetilde{\mathcal I}_{ab}^{p_1,p_2}(u_1,u_2)$,
where $a,b=\pm$ label the Schwinger--Keldysh branches.
The parameters $p_1,p_2$ and the momentum ratios
$u_1,u_2$ follow the conventions of Ref.~\cite{Qin:2023ejc}.
For the derivative couplings relevant to the SE diagram,
the three-point function is obtained from the
$(p_1,p_2)=(0,-2)$ seed in the folded limit $u_2=1$.
In our convention, the kernel is therefore
\begin{equation}
    \mathcal K_\mu(u)
    =
    -\frac12
    \sum_{a,b=\pm}
    \widetilde{\mathcal I}_{ab}^{0,-2}(u,1).
    \label{eq:SE_seed_relation}
\end{equation}
By introducing
\begin{equation}
    \beta_\mu \equiv \mu^2+\frac14
    \label{eq:SE_beta}
\end{equation}
and
\begin{equation}
\begin{aligned}
    C_\mu
    &\equiv
    \Gamma\left(\frac52+\mathrm{i}\mu\right)
    \Gamma(-\mathrm{i}\mu)
    \left[1+\mathrm{i}\sinh(\pi\mu)\right]
\end{aligned}
    \label{eq:SE_Cmu}
\end{equation}
and, for compactness, defining
\begin{equation}
    \mathcal F_\mu(u)
    \equiv
    {}_2F_1
    \left(
    \begin{matrix}
        \frac52+\mathrm{i}\mu,\;
        \frac12+\mathrm{i}\mu
        \\
        1+2\mathrm{i}\mu
    \end{matrix};
    u
    \right) \,,
    \label{eq:SE_auxiliary_function}
\end{equation}
then
the closed-form kernel is
given by
\begin{align}
    \mathcal K_\mu(u)
    ={}&
    \frac{u^3}{4\beta_\mu}
    {}_3F_2
    \left(
    \begin{matrix}
        1,\;1,\;3
        \\
        \frac32-\mathrm{i}\mu,\;
        \frac32+\mathrm{i}\mu
    \end{matrix};
    u
    \right)
    \nonumber\\
    &+
    \frac{\sqrt{\pi}\,u^{5/2}}
         {8\cosh(\pi\mu)}
    \operatorname{Re}
    \left[
        C_\mu
        \left(\frac{u}{4}\right)^{\mathrm{i}\mu}
        \mathcal F_\mu(u)
    \right].
    \label{eq:SE_exact_kernel}
\end{align}
The hypergeometric functions in these expressions
are ordinary, rather than regularized, functions.
At the boundary $u=1$, the kernel is understood
as the limit of the combined expression.

\subsection{Double-exchange kernel}
\label{app:DE_kernel}

Here we give the equal-mass kernel appearing in
Eq.~\eqref{eq:DE_full_shape}.
By defining
\begin{equation}
    h\equiv\frac12+\mathrm{i}\mu,
    \qquad
    \bar h\equiv\frac12-\mathrm{i}\mu,
    \label{eq:DE_h}
\end{equation}
and
\begin{equation}
    c_\mu\equiv
    1-\frac{\mathrm{i}}{\sinh(\pi\mu)}\,,
    \label{eq:DE_cmu}
\end{equation}
the auxiliary functions are 
introduced by
\begin{equation}
    \mathcal H_\mu(z;s)
    \equiv
    \frac{\Gamma(h)\Gamma(z)}{\Gamma(2h)}
    {}_2F_1(h,z;2h;s)
    \label{eq:DE_H}
\end{equation}
and
\begin{equation}
    \mathcal G_\mu(z;s)
    \equiv
    \frac{\Gamma(z)}
         {\Gamma(1+h)\Gamma(1+\bar h)}
    {}_3F_2
    \left(
    \begin{matrix}
        1,\;1,\;z
        \\
        1+h,\;1+\bar h
    \end{matrix};
    s
    \right).
    \label{eq:DE_G}
\end{equation}

We further define
\begin{align}
    a_n(r)
    &\equiv
    \frac{\Gamma(n+h)}
         {\Gamma(n+1)\Gamma(n+2h)}
    r^{n+h-1},
    \label{eq:DE_an}
    \\
    b_n(r)
    &\equiv
    \frac{\Gamma(n+1)}
         {\Gamma(n+1+h)\Gamma(n+1+\bar h)}
    r^n.
    \label{eq:DE_bn}
\end{align}
In terms of these functions, 
the equal-mass kernel is given by 
\begin{equation}
    \mathcal R_\mu(r,s)
    =
    \operatorname{Re}
    \sum_{n=0}^{\infty}
    \mathcal R_{\mu,n}(r,s).
    \label{eq:DE_exact_kernel}
\end{equation}
where the summand is defined as
\begin{align}
    \mathcal R_{\mu,n}(r,s)
    ={}&
    c_\mu a_n(r)s^{h-1}
    \mathcal H_\mu(n+1+2h;s)
    \nonumber\\
    &-
    c_\mu a_n(r)
    \mathcal G_\mu(n+2+h;s)
    \nonumber\\
    &+
    b_n(r)
    \mathcal G_\mu(n+3;s)
    \nonumber\\
    &-
    c_\mu b_n(r)s^{h-1}
    \mathcal H_\mu(n+2+h;s).
    \label{eq:DE_kernel_summand}
\end{align}
Although this representation is not manifestly
symmetric in $r$ and $s$, the equal-mass kernel
satisfies Eq.~\eqref{eq:DE_kernel_symmetry}.

For numerical evaluation of this representation,
the four terms in
Eq.~\eqref{eq:DE_kernel_summand}
are combined at each fixed $n$ before summation.
The individual terms can be much larger than
their combined contribution, so evaluating them
as separate infinite sums can lead to a loss
of numerical precision.

\subsection{Mixed propagator and triple exchange}
\label{app:mixed_propagator}

We define the mixed propagator at leading order
in the quadratic mixing.
Let $a,b\in\{+1,-1\}$ denote the
Schwinger--Keldysh branches.
The massless bulk-to-boundary propagator is
\begin{equation}
    G_a(\eta,k)
    =
    \frac{H^2}{2k^3}
    (1-\mathrm{i}a k\eta)
    e^{\mathrm{i}a k\eta},
    \label{eq:massless_bulk_boundary}
\end{equation}
with
\begin{equation}
    \partial_\eta G_a(\eta,k)
    =
    \frac{H^2\eta}{2k}
    e^{\mathrm{i}a k\eta}.
    \label{eq:massless_bulk_boundary_derivative}
\end{equation}

Let $D_{ab}(\eta,\eta';k)$ denote the
Schwinger--Keldysh propagator of the massive scalar.
Then the mixed propagator is~\cite{Chen:2017ryl}
\begin{equation}
\begin{aligned}
    \mathcal M_a(k;\eta)
    ={}&
    \mathrm{i}\rho
    \sum_{b=\pm1}b
    \int_{-\infty}^{0}
    \mathrm{d}\eta'\,a^3(\eta')
    \\
    &\quad\times
    D_{ab}(\eta,\eta';k)
    \partial_{\eta'}G_b(\eta',k) \,,
\end{aligned}
    \label{eq:mixed_propagator_definition}
\end{equation}
where the Bunch--Davies $\mathrm{i}\epsilon$ prescription
is understood.
For real couplings and real conformal time,
the relation
\begin{equation}
    \mathcal M_-(k;\eta)
    =
    \mathcal M_+^*(k;\eta)
    \label{eq:mixed_propagator_conjugation}
\end{equation}
holds.

On the rotated contour $\eta=\mathrm{i}y$, $y>0$,
the mixed propagator takes the form
in Eq.~\eqref{eq:TE_E_definition}.
Using $h$, $\bar h$, and $c_\mu$ defined in
Eqs.~\eqref{eq:DE_h} and \eqref{eq:DE_cmu},
and introducing
\begin{equation}
    A_\mu(w)
    \equiv
    \frac{\Gamma(h)}{\Gamma(2h)}
    w^{h-1}
    {}_1F_1(h;2h;w)
    \label{eq:mixed_auxiliary_A}
\end{equation}
and
\begin{equation}
    B_\mu(w)
    \equiv
    \frac{
        {}_2F_2
        \left(
        \begin{matrix}
            1,\;1
            \\
            1+h,\;1+\bar h
        \end{matrix};
        w
        \right)
    }{
        \Gamma(1+h)\Gamma(1+\bar h)
    }\,,
    \label{eq:mixed_auxiliary_B}
\end{equation}
then the function $E_\mu (x)$ appearing in Eq.~\eqref{eq:TE_E_definition} is given by
\begin{align}
    E_\mu(x)
    ={}&
    -\frac{\pi}{\cosh(\pi\mu)}
    \left[
        \operatorname{Re}
        \{c_\mu A_\mu(2x)\}
        -B_\mu(2x)
    \right]
    \nonumber\\
    &-
    \mathrm{i}\frac{\pi}{\sinh(\pi\mu)}
    \operatorname{Im}A_\mu(2x).
    \label{eq:mixed_E_explicit}
\end{align}

Substituting Eq.~\eqref{eq:TE_E_definition}
into Eq.~\eqref{eq:TE_mixed_integral}
and changing variables to $T=k_Ty$ gives
Eq.~\eqref{eq:TE_full_shape}.
The real part is taken only after the three
complex mixed propagators have been multiplied.

The same mixed propagator also provides integral
representations for the SE and DE channel bispectra:
\begin{equation}
\begin{aligned}
    B_\phi^{\mathrm{SE},(12|3)}
    ={}&
    -2\lambda_{\mathrm{SE}}\operatorname{Im}
    \int_{-\infty}^{0}
    \mathrm{d}\eta\,a^2(\eta)
    \\
    &\quad\times
    \partial_\eta G_+(\eta,k_1)
    \partial_\eta G_+(\eta,k_2)
    \mathcal M_+(k_3;\eta),
\end{aligned}
    \label{eq:SE_mixed_crosscheck}
\end{equation}
and
\begin{equation}
\begin{aligned}
    B_\phi^{\mathrm{DE},(1|2|3)}
    ={}&
    -2\lambda_{\mathrm{DE}}\operatorname{Im}
    \int_{-\infty}^{0}
    \mathrm{d}\eta\,a^3(\eta)
    \\
    &\quad\times
    \partial_\eta G_+(\eta,k_2)
    \mathcal M_+(k_1;\eta)
    \mathcal M_+(k_3;\eta).
\end{aligned}
    \label{eq:DE_mixed_crosscheck}
\end{equation}
After adding the cyclic channel assignments,
these expressions are used to cross-check
the analytic SE and DE shapes.
Numerical implementation and validation
are described in Appendix~\ref{app:validation}.

\section{Numerical validation and cross-checks}
\label{app:validation}

In this appendix, we summarize the numerical checks used
to validate 
the mixed-propagator calculation and the mass derivatives.
The numerical strategy itself is described in
Sec.~\ref{sec:numerical_implementation};
here we focus on independent representations and convergence tests.

\subsection{Mixed-propagator interpolation and shape evaluation}
\label{app:mixed_numerics}

For numerical evaluation of the mixed-propagator representation,
we use the explicit function $E_\mu(w)$ in
Eq.~\eqref{eq:mixed_E_explicit}.
Since its magnitude varies rapidly at small $w$, we interpolate
the smoother combination
\begin{equation}
    \sqrt{w}\,E_\mu(w)
\end{equation}
as a function of $\ln w$.
The real and imaginary parts are interpolated separately.

At $\mu=1$, we compared the interpolation directly with the
special-function expression over a broad range of arguments.
Using the scaled difference
\begin{equation}
    \delta_E(w)
    \equiv
    \sqrt{w}\,
    \left|
        E_\mu^{\rm interp}(w)
        -
        E_\mu^{\rm direct}(w)
    \right|,
    \label{eq:mixed_interpolation_error}
\end{equation}
the maximum 
uncertainty 
among the tested points was 
\begin{equation}
    \max  \delta_E \simeq 1.6\times10^{-7}.
\end{equation}

The resulting SE, DE, and TE raw shapes were also tested at
representative equilateral, squeezed, and generic triangle
configurations.
For this pointwise comparison, the largest relative discrepancy
was approximately $5.6\times10^{-7}$.
Permutation symmetry and scale invariance were verified numerically
within the precision of the calculation.

\subsection{Analytic cross-checks for single and double exchange}
\label{app:analytic_crosschecks}

For SE and DE, the mixed-propagator representation can be compared
with independent analytic expressions.
This provides a direct check of the normalization, the cyclic channel
assignments, and the numerical time integration.

For the single-exchange bispectrum, we compare the mixed-propagator
integral in Eq.~\eqref{eq:SE_mixed_crosscheck} with the closed-form
kernel in Eq.~\eqref{eq:SE_exact_kernel}.
The comparison is performed both for the individual exchange channels
and for the full permutation-symmetric shape.
At $\mu=1$, using several representative triangle configurations,
we find
\begin{equation}
    \max 
    \left\{
    \frac{
        |S_{\rm SE}^{\rm mixed}-S_{\rm SE}^{\rm closed}|
    }{
        \max(
            |S_{\rm SE}^{\rm mixed}|,
            |S_{\rm SE}^{\rm closed}|
        )
    }
    \right\}
    \simeq
    1.2\times10^{-7},
\end{equation}
for the full shape.
The largest corresponding channel-by-channel discrepancy is
approximately $2.6\times10^{-7}$.

For the double-exchange bispectrum, we compare the
mixed-propagator representation in
Eq.~\eqref{eq:DE_mixed_crosscheck} with the exact single-series
representation in Eq.~\eqref{eq:DE_exact_kernel}.
The four contributions to the summand
$\mathcal R_{\mu,n}$ are combined at fixed $n$ before performing
the sum, as discussed in Appendix~\ref{app:DE_kernel}.
For the validation points used here, truncating the series at
$n_{\max}=40$ gives agreement with the mixed-propagator result
at the level
\begin{equation}
    \max
    \left\{
    \frac{
        |S_{\rm DE}^{\rm mixed}-S_{\rm DE}^{\rm series}|
    }{
        \max(
            |S_{\rm DE}^{\rm mixed}|,
            |S_{\rm DE}^{\rm series}|
        )
    }
    \right\}
    \simeq
    1.1\times10^{-7}.
    \label{eq:DE_mixed_series_error}
\end{equation}
The change between truncations at
$n_{\max}=24$ and $40$ is at most $3.5\times10^{-5}$
for the tested configurations.
The agreement is also obtained separately for the three cyclic
channels.

These comparisons show that the same mixed-propagator implementation
used for the TE shape reproduces the independently known SE and DE
representations with high numerical accuracy.

\subsection{Mass-derivative convergence}
\label{app:mass_derivative_validation}

The mass derivative of the raw shape
is required for calculating the Fisher matrix and is numerically evaluated using the centered finite-difference method as
\begin{equation}
\begin{aligned}
    \partial_\mu S_X^{\rm raw}(k_i;\mu)
    \simeq
    \frac{
        S_X^{\rm raw}(k_i;\mu+\Delta\mu)
        -
        S_X^{\rm raw}(k_i;\mu-\Delta\mu)
    }{
        2\Delta\mu
    }.
\end{aligned}
\end{equation}
Our default choice is
\begin{equation}
    \Delta\mu=0.005.
\end{equation}
At $\mu=1$, we compared the mass derivatives
obtained with
\begin{equation}
    \Delta\mu
    =
    0.01,\qquad
    0.005,\qquad
    0.0025
\end{equation}
at representative momentum configurations for all three topologies.
The change between the results obtained with
$\Delta\mu=0.005$ and $0.0025$, normalized to the shape scale used
in the comparison, is at most $2.5\times10^{-5}$.
The default step therefore provides sufficient accuracy for the
benchmark Fisher 
matrix
calculations.

\section{Strong-mixing numerical implementation and validation}
\label{app:strong_mixing}

Here we summarize the numerical procedure used for the
strong-mixing analysis of Sec.~\ref{sec:strong_mixing}.
Rather than reproducing the derivation of the exact linear
solutions, we take the dressed Schwinger-space leg functions
from Ref.~\cite{Pinol:2026hey} and describe how they are used
to construct the full bispectrum shapes and the corresponding
Fisher diagnostics.

For each pair $(\lambda,\mu_{\rm eff})$, we numerically construct
two dressed leg functions, $\mathbb W_2(\beta)$ and
$\mathbb V(\beta)$. The former corresponds to a time derivative
of the light-field leg, while the latter corresponds to a
massive-field leg. Their exact representations are those of
Ref.~\cite{Pinol:2026hey}. We evaluate the required channel
integrals numerically, tabulate the real and imaginary parts of
the resulting dressed legs on a logarithmic grid in $\beta$,
and use interpolation in the subsequent bispectrum calculation.
At sufficiently small $\beta$, the corresponding analytic soft
expansions are used instead.

Introducing 
\begin{equation}
    q_i\equiv\frac{k_i}{k_T},
    \qquad
    k_T=k_1+k_2+k_3,
    \qquad
    \sum_i q_i=1,
\end{equation}
the three cubic interactions are evaluated by combining these
dressed legs as
\begin{align}
    S_{\dot\phi^{\,2}\sigma}
    \propto{}&
    q_1q_2q_3\,
    \operatorname{Re}
    \int_0^\infty d\xi\,\xi^2e^{-\xi}
    \notag\\
    &\times
    \sum_{\rm cyc}
    \mathbb V(2\xi q_1)
    \mathbb W_2(2\xi q_2)
    \mathbb W_2(2\xi q_3),
    \label{eq:strong_shape_phiphi_sigma}
    \\
    S_{\dot\phi\sigma^2}
    \propto{}&
    q_1q_2q_3\,
    \operatorname{Re}
    \int_0^\infty d\xi\,\xi^2e^{-\xi}
    \notag\\
    &\times
    \sum_{\rm cyc}
    \mathbb W_2(2\xi q_1)
    \mathbb V(2\xi q_2)
    \mathbb V(2\xi q_3),
    \label{eq:strong_shape_phi_sigma_sigma}
    \\
    S_{\sigma^3}
    \propto{}&
    q_1q_2q_3\,
    \operatorname{Re}
    \int_0^\infty d\xi\,\xi^2e^{-\xi}
    \prod_{i=1}^{3}\mathbb V(2\xi q_i).
    \label{eq:strong_shape_sigma3}
\end{align}
These three contributions reduce to the SE, DE, and TE
bispectra, respectively, in the weak-mixing limit. The
proportionality signs in
Eqs.~\eqref{eq:strong_shape_phiphi_sigma}--\eqref{eq:strong_shape_sigma3}
suppress fixed overall factors associated with each
interaction. These factors cancel in the weak-limit-matched
reduced-amplitude convention of
Eq.~\eqref{eq:strong_mixing_reduced_bispectrum} and therefore
need not be specified for the forecasts considered 
in this paper.

For the normalization-independent diagnostics
$\mathcal Q$ and $\mathcal Q^\perp$, an overall rescaling of
the bispectrum can be absorbed into the amplitude parameter
and does not affect the inferred mass information at fixed
signal-to-noise ratio. We can therefore construct these
quantities directly from the momentum dependence of the
strong-mixing shapes.

For the absolute signal-to-noise ratios and mass uncertainties
shown in Sec.~\ref{sec:strong_mixing}, we adopt the
reduced-amplitude normalization~\eqref{eq:strong_mixing_reduced_bispectrum}. We first include the exact
strong-mixing correction to the curvature power-spectrum
normalization through the factor $R^{-3/2}$, with $R$ defined
in Eq.~\eqref{eq:strong_mixing_R}. We then factor out the
leading weak-mixing dependence $\lambda^{n_V}$, with
$n_V=1,2,3$ for $\dot\phi^{\,2}\sigma$,
$\dot\phi\,\sigma^2$, and $\sigma^3$, respectively, and fix
the remaining overall normalization by matching
it 
to the
weak-mixing limit at $\mu_{\rm eff}=1$. 

For each fixed $\lambda$, the mass derivative is evaluated using
the centered finite-difference 
method
\begin{equation}
    \left.
    \partial_{\mu_{\rm eff}}S
    \right|_\lambda
    \simeq
    \frac{
        S(\mu_{\rm eff}+\Delta\mu_{\rm eff},\lambda)
        -
        S(\mu_{\rm eff}-\Delta\mu_{\rm eff},\lambda)
    }{
        2\Delta\mu_{\rm eff}
    },
\end{equation}
with $\Delta\mu_{\rm eff}=0.005$ in the main calculation. 
For the absolute diagnostics, the finite difference is
taken after including the factor $R^{-3/2}$, so that its
$\mu_{\rm eff}$ dependence is included in the mass
derivative.  The factors $\lambda^{-n_V}$ and the
weak-limit reference normalization are held fixed when
taking the derivative at fixed $\lambda$.

The resulting shapes and mass derivatives are evaluated on
the same triangle grid and with the same $100\,\mathrm{km}$
survey weights used in the weak-mixing analysis.
From these we construct the normalization-independent
diagnostics $\mathcal Q$ and $\mathcal Q^\perp$, with the
latter including the joint projection over the local,
equilateral, and orthogonal templates.
Using the reduced-amplitude convention described above, we
also evaluate the full signal-to-noise ratio,
$\sigma_{\mu_{\rm eff}}$, and
$\sigma_{\mu_{\rm eff}}^\perp$.
For completeness, we additionally compute
the derivative alignment diagnostics
$1-r_{f\mu_{\rm eff}}^2$ and
$1-(r_{f\mu_{\rm eff}}^\perp)^2$
in the reduced-amplitude convention specified above.

As a validation of the calculation, 
we checked that the normalization-independent quantities
$\mathcal Q$ and $\mathcal Q^\perp$ reproduce their
weak-mixing SE, DE, and TE limits at both
$\mu_{\rm eff}=1$ and $2$ at $\lambda=0.01$.
At $\mu_{\rm eff}=1$, the weak-limit-matched normalization
also reproduces the weak-mixing signal-to-noise ratios and
mass uncertainties 
with the precision of
$10^{-3}$ level or better.
We also check the stability of the results under reducing
$\Delta\mu_{\rm eff}$ to $0.0025$ and under refining the
numerical integration grids.
For the two-dimensional scan shown in
Fig.~\ref{fig:strong_mixing_2d}, we additionally refine
the parameter grid around regions where
$\mathcal Q_V$ and $\mathcal Q_V^\perp$
vary rapidly.
At the representative parameter points tested,
the relative changes in these diagnostics under
numerical refinement and reduction of the
mass-derivative step are below approximately $0.02\%$.
The color maps are constructed by linear interpolation
of the logarithms of the diagnostics between the
calculated points.
Finally, the template-marginalized calculation is
independently verified using the equivalent
Schur-complement construction.

\bibliographystyle{apsrev4-1}
\bibliography{Refs}

\end{document}